\documentclass[aip,graphicx]{revtex4-1}
\usepackage{array}[=2016-10-06]
\usepackage{kotex}
\usepackage{graphicx} % Required for inserting images
\usepackage{booktabs}
\usepackage{xcolor}
\usepackage{subcaption}
\usepackage{multirow}
\usepackage{amsmath} % For \text and advanced math
\usepackage{pifont}
\usepackage{hyperref}
\hypersetup{
    colorlinks=true,
    linkcolor=black,
    citecolor=black,
    urlcolor=black
}
\usepackage{tabularx}
\usepackage{multirow}
\draft % marks overfull lines with a black rule on the right

\begin{document}
\setcitestyle{numbers,square}
\renewcommand{\bibnumfmt}[1]{[#1]\ }

\title{Effects of Solid–Solid Collisions on Alumina Particle Dispersion in High-Altitude Solid Rocket Motor Exhaust Plumes} %Title of paper



\author{Jongwoo Kim}
\affiliation{Department of Aerospace Engineering,
Korea Advanced Institute of Science and Technology,
Daejeon, 34141, Republic of Korea}

\author{Dohyung Lee}
\affiliation{Agency for Defense Development,
Daejeon, 34186, Republic of Korea}

\author{Eunji Jun}
\email{eunji.jun@kaist.ac.kr}
\affiliation{Department of Aerospace Engineering,
Korea Advanced Institute of Science and Technology,
Daejeon, 34141, Republic of Korea}

\date{\today}

\begin{abstract}
High-altitude solid rocket motor exhaust plumes are multiscale flows comprising combustion gas and alumina particles spanning a wide range of sizes.  Accurate prediction of these plumes requires accounting for gas–gas, gas–solid, and solid–solid interactions. Although solid–solid collisions have often been neglected because of the low solid volume fraction, relative motion among alumina particles of different sizes can lead to collisions that alter their trajectories. This study investigates how solid–solid collisions affect alumina particle dispersion in these plumes. Within the direct simulation Monte Carlo framework, gas–solid interactions are modeled with a hybrid of the Burt and gas–solid synchronous models, while solid–solid collisions are modeled with the hard-sphere model. STAR-27 plume simulations assess the effects of gas–solid and solid–solid interactions. A parametric study examines how alumina particle dispersion depends on the coefficient of restitution, particle sizes and velocities at the nozzle exit, the particle size distribution, and its discretization into size classes. Solid–solid collisions increase the dispersion angle from $19.4^\circ$ to $48.7^\circ$ under identical solid-particle inflow conditions. Velocity differences among alumina particles promote solid–solid collisions, while differences in particle size amplify the resulting velocity changes, thereby increasing dispersion. Predicted dispersion increases as more size classes are used to represent the alumina particle size distribution. For the distribution with the larger mass-median diameter, the dispersion angle reaches $86.2^\circ$, and some alumina particles move upstream, potentially increasing the risk of impingement on the rocket surface.
\end{abstract}


\maketitle %\maketitle must follow title, authors, abstract and \pacs

\section{Introduction}
\label{sec:Introduction}
\begin{figure}
    \centering
    \includegraphics[width=1.0\linewidth]{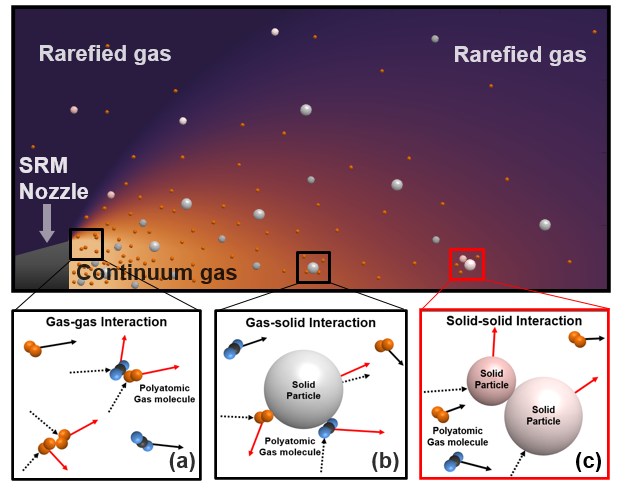}
    \caption{Schematic of the multiscale and multiphase flow in an SRM exhaust plume, showing (a) gas–gas, (b) gas–solid, and (c) solid–solid collisions.}
    \label{fig:concept image}
\end{figure}

% 1.1.1.1. Importance of high-altitude SRM plume modeling
Solid rocket motors (SRMs) are used in space launch and orbital transfer missions as boosters, upper-stage motors, and kick motors\cite{guery2010solid, okninski2022solid}. SRM combustion products contain a large amount of condensed-phase material, including soot, frozen fuel, and aluminum-containing compounds\cite{shin2024approach, carlotti2021experimental}. Among these materials, alumina particles, which constitute 30–40\% of the total product mass, are released from the nozzle together with the combustion gas\cite{burt2007high, hoglund1962recent, binauld2019numerical, cross2017two, shin2024approach, shin2024two, gimelshein2009analysis, bernigaud2026impact, dupays2002two}. In upper-stage and orbital transfer applications, SRMs operate in highly rarefied environments. Under these conditions, the low ambient pressure can result in an underexpanded exhaust plume and plume-induced backflow near the rocket surface\cite{fu2025jet}. Within the plume, hot alumina particles may impinge on the rocket surface, imposing thermal and mechanical loads that can cause surface erosion and other damage. Therefore, accurate prediction of plume behavior, including the gas flow and alumina particle trajectories, is necessary to assess the resulting surface loads and potential damage.

% 1.1.1.2 Multiphase and multiscale characteristics
An SRM exhaust plume is both multiscale and multiphase. The high-density combustion gas accelerates as it expands from the nozzle into the rarefied atmosphere at high altitude, producing a plume that spans a wide range of rarefaction. Additionally, the exhaust plume contains solid alumina particles, making it a gas–solid multiphase flow\cite{song2024investigation,carlotti2021experimental}. Figure~\ref{fig:concept image} illustrates three types of collisions: gas–gas collisions, which drive the molecular velocity distribution toward local equilibrium; collisions between gas molecules and alumina particles, which exchange momentum and energy; and collisions between alumina particles, which can redirect particle trajectories and dissipate kinetic energy.

% 1.1.1.3. previous studies of gas–gas interaction and gas–solid interaction
Previous studies have developed gas–solid interaction models to account for the multiscale and multiphase nature of SRM exhaust plumes. Using a continuum description of the gas, Dupays, Binauld \textit{et al.}, and Bernigaud \textit{et al.} employed semi-empirical drag and heat-transfer correlations to represent momentum and energy exchange between the combustion gas and alumina particles within an Eulerian framework\cite{dupays2002two, binauld2019numerical, bernigaud2026impact}. Using Lagrangian formulations, Golafshani \textit{et al.}, Yang \textit{et al.}, and Wang \textit{et al.} tracked individual alumina particles subject to aerodynamic forces and heat transfer, with feedback from alumina particles incorporated into the gas equations through source terms\cite{golafshani1989computation, yang2022study, wang2022experimental}. Because a continuum description of the gas loses validity in non-equilibrium rarefied regions, gas–solid interaction models have also been developed within the direct simulation Monte Carlo (DSMC) framework, a stochastic method for solving the Boltzmann equation. Gallis \textit{et al.} introduced a one-way-coupled model based on the Maxwell–Lord gas–surface interaction model for momentum and energy transfer between monatomic gas molecules and spherical particles\cite{gallis2001approach}. Burt \textit{et al.} extended the model to two-way coupling between solid particles and polyatomic gas molecules, and Gimelshein \textit{et al.} added multiple thermal accommodation coefficients and a coordinate transformation to reduce computational cost\cite{burt2004development, gimelshein2004influence}. Burt’s model assumes locally free-molecular flow, limiting its applicability when the flow around an alumina particle is in the continuum regime. Shin \textit{et al.} proposed the gas–solid synchronous (GSS) model to address this limitation of Burt's model\cite{shin2024approach}. The GSS model can be applied in the continuum regime, but its assumption of a Maxwell–Boltzmann gas velocity distribution limits its use to near-equilibrium gas flows. Shin developed a Burt–GSS hybrid model applicable to both continuum and rarefied regimes\cite{shin2024particle}.

% 1.1.1.4. previous studies of solid–solid interaction and study motivation
Solid–solid interactions have been considered inside SRM nozzles\cite{sheng2025numerical, zhu2026numerical}. Sheng \textit{et al.} modeled collisions among uniformly sized alumina particles inside the nozzle using the discrete element method (DEM). The results showed that collisions can be important even among uniformly sized alumina particles\cite{sheng2025numerical}. Zhu \textit{et al.} used DEM to model collisions among alumina particles of different sizes inside the nozzle and demonstrated that solid–solid collisions reduce thrust and enhance alumina particle dispersion\cite{zhu2026numerical}. In the exhaust plume, solid–solid interactions have been neglected due to the expected low collision frequency and the assumption that motion of solid particles is dominated by drag at low solid volume fractions\cite{shin2024approach, capecelatro2022modeling, burt2007high, gimelshein2009analysis, binauld2019numerical}. However, Morris \textit{et al.} found that solid–solid collisions substantially altered lunar dust dispersion despite low solid volume fractions and low collision frequency, indicating that such collisions may also be important in SRM exhaust plumes\cite{morris2015approach}. Like lunar dust, alumina particles released from an SRM have a wide range of sizes, and size-dependent inertia causes alumina particles of different sizes to acquire different velocities through gas–solid interactions\cite{carlotti2021experimental, hermsen1981aluminum}. The resulting relative motion can induce solid–solid collisions when faster alumina particles catch up with slower ones ahead of them. Therefore, the influence of solid–solid collisions on alumina particle dispersion in SRM exhaust plumes should be examined.

% 1.1.1.5 Research objective and thesis organization
In this study, the Burt–GSS hybrid and hard-sphere (HS) models are implemented within the DSMC framework to investigate the effects of solid–solid collisions on alumina particle dispersion in SRM exhaust plumes. The HS model is verified through momentum and energy conservation tests. SRM exhaust plumes are simulated with and without solid–solid collisions to assess how these collisions affect alumina particle dispersion. A parametric study then evaluates how alumina particle dispersion depends on factors affecting solid–solid collisions. The rest of the paper is organized as follows. Sec.~\ref{sec:Physical models} describes the gas–gas, gas–solid, and solid–solid interaction models used to simulate SRM exhaust plumes. Sec.~\ref{sec:Numerical methods} presents the numerical implementation of the physical models within the DSMC framework. Sec.~\ref{sec:Verification of Hard Sphere model} presents the verification of the HS model implementation. Sec.~\ref{sec:Result and discussion} presents the SRM simulation results and analyzes the effects of solid–solid collisions. Sec.~\ref{sec:Conclusion} summarizes the findings and discusses future work.

\section{Physical models}
\label{sec:Physical models}
\subsection{Gas–gas interaction}
\label{subsec:Gas-gas interaction}
%2.1.1.1. Describe of Boltzmann equation and gas–gas collision model
Gas–gas interactions are modeled using the Boltzmann equation. The Boltzmann equation describes the evolution of the velocity distribution function resulting from molecular transport and binary collisions between gas molecules. The Boltzmann equation is represented as
\begin{equation}
    \label{eq:boltzmann}
    \frac{\partial}{\partial t}(n f) + \vec{c} \cdot \frac{\partial}{\partial \vec{r}}(n f) + \frac{\vec{F}}{m} \cdot \frac{\partial}{\partial \vec{c}}(n f)
    =
    \int_{-\infty}^{\infty} \int_{0}^{4\pi} n^{2} \bigl[ f^{*} f_{1}^{*} - f f_{1} \bigr] c_{r} \sigma \, d\Omega \, d\vec{c}_{1},
\end{equation}
where $t$ is the time, $n$ is the number density, $f(t, \vec{r}, \vec{c})$ is the velocity distribution function, $\vec{r}$ is the position vector, $\vec{c}$ is the velocity, $\vec{F}$ is the external force, $m$ is the molecular mass, $c_{r}$ is the relative speed, $\sigma$ is the differential collision cross-section, $\Omega$ is the solid angle of deflection, the superscript * denotes the post-collision properties, and the subscript 1 denotes the collision partner's properties. The left-hand side of the equation describes the evolution of the velocity distribution function due to molecular transport and external forces, while the right-hand side represents the change in the velocity distribution function due to binary collisions. The variable soft sphere (VSS) model describes these collisions while capturing the temperature dependence of viscosity and the self-diffusion coefficient\cite{bird1994molecular}. To account for internal energy exchange during molecular collisions, the Larsen–Borgnakke (LB) model supplements the VSS model by redistributing energy between the translational and rotational modes of polyatomic gas molecules.

\subsection{Gas–solid interaction}
\label{subsec:Gas-solid interaction}
Gas–solid interactions are treated as gas–surface interactions because solid particles are much larger and heavier than gas molecules\cite{shin2024approach}. 
\subsubsection{Burt's two-way coupled model}
\label{subsec:Burt's two-way coupled model}
% 2.2.1.1. Description of Burt's model and limitation
Burt’s model describes the incidence and reflection of gas molecules on the solid particle surface under the assumption of locally free-molecular flow around the solid particle\cite{burt2004development}. This assumption requires a sufficiently large solid particle Knudsen number, $Kn_D$, which characterizes the local gas flow rarefaction around the solid particle and is defined as
\begin{equation}
    Kn_D = \frac{{\lambda}}{{D}},
    \label{eq:knudsen_number}
\end{equation}
where $\lambda$ is the local gas mean free path and $D$ is the solid particle diameter. Under the locally free-molecular assumption, Burt’s model uses the local gas velocity distribution to describe the velocity distribution of gas molecules incident on the solid particle surface. The reflected gas molecular velocities are determined using the Maxwell gas–surface interaction (GSI) model, which prescribes specular or isothermal diffuse reflection based on the accommodation coefficient of the solid particle surface. Based on the momentum and energy changes of colliding gas molecules, the average force, $\vec{F}_{s,k}[\vec{u}_{r}]$, and average heat transfer rate, $\dot{Q}_{s,k}[\vec{u}_{r}]$, exerted on a solid particle by gas molecules of species $k$ with velocity $\vec{u}_{g}$ are derived from the conservation laws as
\begin{equation}
    \vec{F}_{s,k}\left[\vec{u}_{r}\right]
    =n_k[\vec{u}_g]\pi R_{s}^2
    \left\{
        m_{g,k}\left|\vec{u}_{r}\right|
        + \frac{\tau}{3}\sqrt{2\pi m_{g,k}k_B T_{s}}
    \right\}
    \vec{u}_{r},
    \qquad
    \label{eq:Burt_force}
\end{equation}
\begin{equation} 
    \dot{Q}_{s,k}\left[\vec{u}_{r}\right]
    = n_k[\vec{u}_g]\pi R_{s}^2\tau
    \left\{
        \frac{1}{2}m_{g,k}\left|\vec{u}_{r}\right|^2
        + e_{\mathrm{rot},k}[\vec{u}_g]
        - \left(2+\frac{1}{2}\Lambda_k\right)k_B T_{s}
    \right\}
    \left|\vec{u}_{r}\right|,
    \label{eq:Burt_heat}
\end{equation}
where $k$ is the gas species index, $\vec{u}_r=\vec{u}_g -\vec{u}_s$ is the relative velocity of the gas molecules, $\vec{u}_g$ is the gas molecular velocity, $\vec{u}_s$ is the solid particle velocity, $n_k[\vec{u}_g]$ is the number density of the gas molecules of species $k$ and velocity $\vec{u}_{g}$, $R_s$ is the radius of the spherical solid particle, $m_{g,k}$ is the molecular mass of the gas species $k$, $\tau = (T_{in}-T_{rf})/(T_{in}-T_s)$ is the thermal accommodation coefficient of the solid particle surface, $T_{in}$ is the temperature of incident gas molecules, $T_{rf}$ is the temperature of reflected gas molecules, $T_s$ is the solid particle temperature, $k_B$ is the Boltzmann constant, $e_{\mathrm{rot},k}[\vec{u}_g]$ is the average rotational energy of the gas molecules of species $k$ and velocity $\vec{u}_g$, and $\Lambda_k$ is the number of rotational degrees of freedom of the gas species $k$. The total force, $\vec{F}_s$, and heat transfer rate, $\dot{Q}_s$, on the solid particle can be obtained by integrating $\vec{F}_{s,k}[\vec{u}_{r}]$ and $\dot{Q}_{s,k}[\vec{u}_{r}]$ over all gas molecular velocities and summing them over all gas species. Burt’s model becomes inaccurate when $Kn_D$ is not sufficiently large because near-surface gas–gas collisions can no longer be neglected. The assumptions and limitations of Burt’s model are summarized in Table~\ref{tab:Assumptions}.

\subsubsection{Gas–solid synchronous model}
\label{subsec:Gas-solid synchronous model}
% 2.2.2.1. Description of GSS model and limitation
The gas–solid synchronous (GSS) model employs semi-empirical correlations to determine $\vec{F}_s$ and $\dot{Q}_s$ exerted on a solid particle\cite{shin2024approach}. $\vec{F}_s$ is calculated using the drag equation as
% Requires: \usepackage{amsmath}
\begin{equation}
    \vec{F}_{s} = \frac{1}{2} \rho_g \left( \vec{U}_g - \vec{u}_{s} \right) \left| \vec{U}_g - \vec{u}_{s} \right| \pi R_{s}^2 C_D,
    \label{eq:GSS_force}
\end{equation}
where $\rho_g$ is the gas density, $\vec{U}_g$ is the gas bulk velocity, and $C_D$ is the drag coefficient. $\dot{Q}_s$ is evaluated by interpolating between the heat transfer rates in the locally free-molecular and continuum regimes, $\dot{Q}_{FM}$ and $\dot{Q}_{CM}$, respectively. The analytical expression for $\dot{Q}_{FM}$ is given by
\begin{equation}
    \dot{Q}_{FM} = \sum_{k=1}^{M_g} \tau m_{g,k} n_{g,k} \left( \frac{2 k_B T_g}{m_{g,k}} \right)^{3/2} \pi R_{s}^2 \left( k_1[s_{k}] - \frac{T_{s}}{T_g} k_2[s_{k}] + \frac{1}{4} \Lambda_k \left( 1 - \frac{T_{s}}{T_g} \right) k_2[s_{k}] \right) ,
    \label{eq:Burt_FM_heat}
\end{equation}
where $M_g$ is the number of gas species, $n_{g,k}$ is the number density of gas species $k$, $T_g$ is the gas temperature,  $s_k=|\vec{U}_g-\vec{u}_s|\sqrt{\frac{m_{g,k}}{2k_BT_g}}$ is the molecular speed ratio of the solid particle, and $k_1[s]$ and $k_2[s]$ are the subsidiary functions introduced by Gallis \textit{et al.}\cite{gallis2001approach}. $\dot{Q}_{CM}$ is calculated using an empirical correlation as
\begin{equation}
    \dot{Q}_{CM} = \pi D \kappa_g (T_r - T_{s}) Nu,
    \label{eq:Burt_CM_heat}
\end{equation}
where $\kappa_g$ is the thermal conductivity of the gas, $T_r$ is the recovery temperature, and $Nu$ is the average Nusselt number. Using $\dot{Q}_{FM}$ and $\dot{Q}_{CM}$, Sherman's interpolation scheme is applied to determine $\dot{Q}_s$\cite{sherman1963survey}. Based on $\vec{F}_s$ and $\dot{Q}_s$ exerted on a solid particle, the corresponding changes in the gas bulk velocity and internal energy are calculated using the conservation laws. The GSS model uses the Maxwell–Boltzmann distribution and the equipartition theorem to determine the velocities and rotational energies of gas molecules from the bulk gas states. The semi-empirical force and heat transfer models accommodate different flow regimes around a solid particle without restricting $Kn_D$. However, the use of the Maxwell–Boltzmann distribution prevents the GSS model from reproducing non-equilibrium gas velocity distributions, limiting its applicability to near-equilibrium gas flows with $Kn_L \ll 1$, where $Kn_L=\lambda/L$ and $L$ is a characteristic length scale.
\subsubsection{Burt–GSS hybrid model}
\label{subsec:Burt-GSS hybrid model}
\begin{table}[h]
    \caption{Assumptions for the gas–solid interaction models and the hard-sphere model.}
    \label{tab:Assumptions}
    \centering
    \begin{tabular}{p{0.08\linewidth} p{0.72\linewidth} p{0.18\linewidth}}
        \hline \hline
        \# & Assumption & \centering  Physical model \tabularnewline
        \hline
        \ding{172} & A solid particle is much larger and heavier than a gas molecule. & \centering  Burt, GSS \tabularnewline
        \ding{173} & The diameter of a solid particle is negligibly small compared to the local mean free path ($Kn_{D} \gg 1$). & \centering  Burt \tabularnewline
        \ding{174} & The gas flow is in the continuum regime where the gas velocity distribution follows the Maxwell–Boltzmann distribution ($Kn_{L} \ll 1$). & \centering GSS \tabularnewline
        \ding{175} & Radiative heat transfer between the gas and solid particles is neglected. & \centering  Burt, GSS \tabularnewline
        \ding{176} & A solid particle is perfectly spherical. & \centering  Burt, GSS, HS \tabularnewline
        \ding{177} & The temperature is spatially uniform within each solid particle. & \centering  Burt, GSS, HS \tabularnewline
        \ding{178} & A solid particle does not agglomerate or break up. & \centering  Burt, GSS, HS \tabularnewline
        \ding{179} & A solid particle is chemically inert and does not melt or crystallize. & \centering  Burt, GSS, HS \tabularnewline
        \ding{180} & A solid particle does not rotate. & \centering  Burt, GSS, HS \tabularnewline
        \ding{181} & The normal and tangential coefficients of restitution are equal and constant. & \centering HS \tabularnewline
        \hline \hline
    \end{tabular}
\end{table}

% 2.2.3.1. Description of Burt-GSS hybrid model
Spatial variation in flow rarefaction within an SRM exhaust plume results in gas–solid interaction regimes that cannot be adequately described by either model alone. Therefore, the present study employs a Burt-GSS hybrid model, which selects the appropriate gas–solid interaction model for each solid particle\cite{shin2024particle}. Model selection is based on $Kn_D$, which allows the applicability of Burt’s model to be assessed separately for solid particles of different sizes. Burt’s model is applied to solid particles with $Kn_D\gg1$, while the GSS model is used when the locally free-molecular assumption is not satisfied, provided that the bulk gas flow remains in the continuum regime with $Kn_L\ll1$. The assumptions of Burt's model and the GSS model are summarized in Table~\ref{tab:Assumptions}\cite{burt2004development,shin2024approach}. Note that the Burt–GSS hybrid model is not applicable when the solid particle diameter exceeds the local gas mean free path in rarefied or transitional gas flows.

\subsection{Solid–solid interaction}
\label{subsec:Solid–solid interaction}
% 2.3.1.1. Description of Hard Sphere model
The solid–solid interaction is modeled using the hard-sphere (HS) model, which describes instantaneous binary collisions between solid particles. The present formulation assumes non-rotating spherical solid particles with equal and constant normal and tangential coefficients of restitution, as summarized in Table~\ref{tab:Assumptions}. The common coefficient of restitution $e$ describes collision inelasticity by relating the pre- and post-collision normal and tangential components of the relative velocity as
\begin{equation}
    \vec{u}_{r,ij,n}^{*} = -e\vec{u}_{r,ij,n},
    \label{eq:relative_velocity_n}
\end{equation}
\begin{equation}
    \vec{u}_{r,ij,t}^{*} = e\vec{u}_{r,ij,t},
    \label{eq:relative_velocity_t}
\end{equation}
where $\vec{u}_{r,ij,n} = \vec{u}_{i,n}-\vec{u}_{j,n}$ and $\vec{u}_{r,ij,t}=\vec{u}_{i,t}-\vec{u}_{j,t}$ are the normal and tangential components of the relative velocity $\vec{u}_{r,ij}=\vec{u}_{i}-\vec{u}_{j}$, respectively, and the superscript $*$ denotes post-collision quantities. From linear momentum conservation and the definition of $e$, $\vec{u}_i^*$ and $\vec{u}_j^*$ are derived as
\begin{equation}
    \vec{u}_i^{*} = \vec{u}_i - \frac{m_j}{m_i + m_j} \left[ (1 + e)\vec{u}_{r,ij,n} + (1 - e)\vec{u}_{r,ij,t} \right],
    \label{eq:post_collision_velocity_i}
\end{equation}
\begin{equation}
    \vec{u}_j^{*} = \vec{u}_j + \frac{m_i}{m_i + m_j} \left[ (1 + e)\vec{u}_{r,ij,n} + (1 - e)\vec{u}_{r,ij,t} \right],
    \label{eq:post_collision_velocity_j}
\end{equation}
where \(m_i\) and \(m_j\) are the solid particle masses. The kinetic energy of the collision pair is conserved only in an elastic collision ($e=1$). In the case of an inelastic collision ($e<1$), part of the kinetic energy associated with the relative motion is dissipated. From total energy conservation, the dissipated kinetic energy $\Delta E_{\text{diss}}$ is derived as 
\begin{equation}
    \Delta E_{\text{diss}} = (1 - e^2)\,\frac{1}{2}\frac{m_im_j}{m_i+m_j}\left|\vec{u}_{r,ij}\right|^2.
    \label{eq:dissipated_KE}
\end{equation}
$\Delta E_{\text{diss}}$ is assumed to be converted into internal energy. The increases in the internal energies of solid particles $i$ and $j$, $\Delta E_{i,\text{int}}$ and $\Delta E_{j,\text{int}}$, are derived from their kinetic energies in the center-of-mass frame as
\begin{equation}
    \Delta E_{i,\text{int}} = (1 - e^{2}) \frac{1}{2} m_{i}\left|\vec{u}_i -\vec{u}_{\mathrm{cm}}\right|^{2}, 
    \label{eq:E_int_i}
\end{equation}
\begin{equation}
    \Delta E_{j,\text{int}} = (1 - e^{2}) \frac{1}{2} m_{j} \left|\vec{u}_j-\vec{u}_{\mathrm{cm}} \right|^{2},
    \label{eq:E_int_j}
\end{equation}
where the center-of-mass velocity $\vec{u}_{\mathrm{cm}}$ is given by
\begin{equation}
    \label{eq:center_of_mass_velocity}
    \vec{u}_{\mathrm{cm}} = \frac{m_{i} \vec{u}_{i} + m_{j} \vec{u}_{j}}{m_{i} + m_{j}}.
\end{equation}
These expressions ensure that the sum of $\Delta E_{i,\text{int}}$ and $\Delta E_{j,\text{int}}$ equals $\Delta E_{\text{diss}}$. The corresponding temperature increases $\Delta T_{s,i}$ and $\Delta T_{s,j}$ of solid particles $i$ and $j$ are calculated as
\begin{equation}
    \Delta T_{s,i} = \frac{\Delta E_{i,\text{int}}}{m_{i} c_{p,i}},
    \label{eq:del_T_i}
\end{equation}
\begin{equation}
    \Delta T_{s,j} = \frac{\Delta E_{j,\text{int}}}{m_{j} c_{p,j}},
    \label{eq:del_T_j}
\end{equation}
where $c_{p,i}$ and $c_{p,j}$ are the specific heat capacities of the colliding solid particles.

% 2.3.1.2. Limitations of solid–solid interaction model
The HS model can be used in dilute solid particle regions dominated by binary collisions but is unsuitable for dense solid particle regions where sustained or simultaneous contacts among multiple solid particles become important\cite{morris2015approach, kroells2025study}. Neglecting solid-particle rotation and assigning all dissipated translational kinetic energy to internal energy may overestimate the temperature rise. Using a common constant $e$ neglects differences between the normal and tangential collision responses and their dependence on impact conditions, introducing uncertainty into the predicted energy dissipation and post-collision trajectories. Because appropriate experimental data for the relevant impact conditions are unavailable, assumed values of $e$ are used.

\section{Numerical Methods}
\label{sec:Numerical methods}
\begin{figure}
    \centering
    \includegraphics[width=1\linewidth]{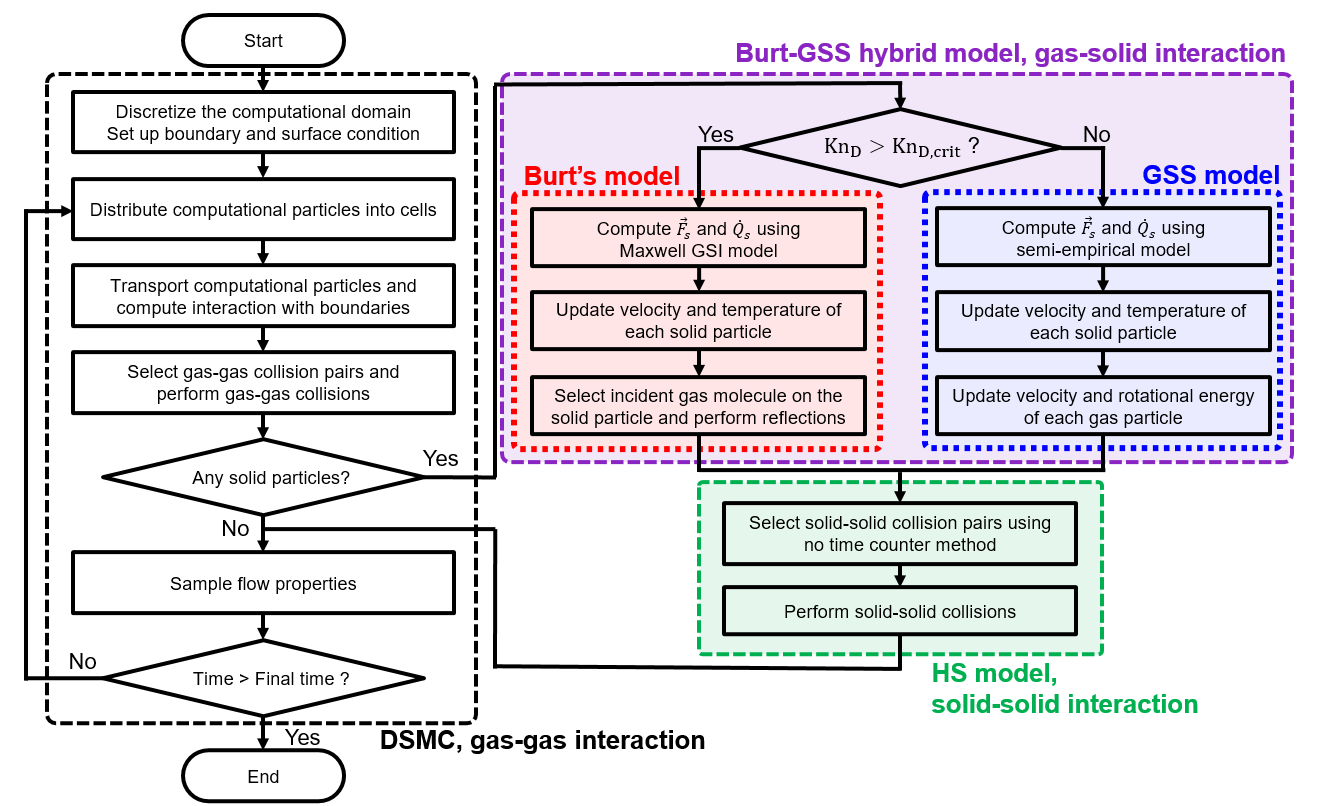}
    \caption{Flowchart for multiscale two-phase flow simulation in the DSMC framework.}
    \label{fig:flow chart}
\end{figure}
The gas flow is analyzed using DSMC, which tracks computational gas particles that each represent a large number of real gas molecules\cite{bird1994molecular}. Computational solid particles are introduced into the DSMC framework to describe gas–solid two-phase flow by accounting for gas–solid and solid–solid interactions. For gas–solid interactions, the Burt–GSS hybrid model selects either Burt’s model or the GSS model for each computational solid particle based on $Kn_D=\lambda/D$, with $\lambda$ evaluated for each cell\cite{burt2004development, shin2024approach, shin2024particle}. The selected model is used to update the velocities and temperatures of the computational solid particles and the velocities and rotational energies of the computational gas particles. Solid–solid interactions are treated using the HS model. The no-time-counter (NTC) method determines the number of solid–solid collision trials and samples candidate collision pairs within each cell\cite{schmidt2000droplet}. Each candidate pair is tested using an acceptance probability based on its relative speed and collision cross section. The velocities and temperatures of the solid particles in accepted pairs are then updated using the HS collision relations. The overall procedure shown in Fig.~\ref{fig:flow chart} is implemented in SPARTA, an open-source DSMC solver developed by Sandia National Laboratories\cite{plimpton2019direct}.

\section{Verification of Hard-Sphere model}
\label{sec:Verification of Hard Sphere model}
% 4.1.1.1.  Flow conditions and computational domain
\begin{figure}[b]
    \centering
    \includegraphics[width=0.7\linewidth]{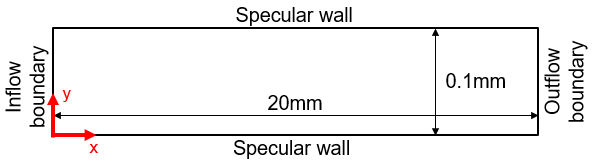}
    \caption{Computational domain and boundary conditions for HS model verification.}
    \label{fig:Computational domain for verification}
\end{figure}
The implemented HS model is verified by examining the conservation of momentum and energy\cite{burt2004development}. Fig.~\ref{fig:Computational domain for verification} shows the 2D rectangular computational domain with a width of $0.02$ m and a height of $1\times10^{-4}$ m. The left and right boundaries serve as the inlet and outlet, respectively, while the upper and lower walls are treated as specularly reflecting surfaces. The domain is divided into $4000\times20$ uniform square cells, and the time step is set to $1.5\times10^{-9}$ s. Alumina particles with diameters of $3~\mu\mathrm{m}$ and $6~\mu\mathrm{m}$ are introduced uniformly across the inflow boundary with the velocities listed in Table~\ref{tab:solid_inflow_conditions} to induce solid–solid collisions, including collisions between particles of different masses. The density and specific heat capacity of the alumina particles are set to $3970~\mathrm{kg/m^3}$ and $765~\mathrm{J/(kg\cdot K)}$, respectively. To evaluate kinetic energy dissipation as a function of the coefficient of restitution, four values ($e=1.0$, 0.8, 0.6, and 0.4) are considered. A total of 1.3 million computational solid particles are used, and flow properties are sampled over 300,000 time steps after the flow reaches steady state.

\begin{table}
    \centering
    \caption{Alumina particle inflow conditions for HS model verification.}
    \label{tab:solid_inflow_conditions}

    \small
    \setlength{\tabcolsep}{8pt}

    \begin{tabular}{ccccc}

    \hline\hline

    $D_{s,\mathrm{ver}}$ [$\mu$m]
    & $n_{s,\mathrm{ver}}$ [$\mathrm{m^{-3}}$]
    & $U_{s,x,\mathrm{ver}}$ [m/s]
    & $U_{s,y,\mathrm{ver}}$ [m/s]
    & $T_{s,\mathrm{ver}}$ [K] \\

    \hline

    3 & $9.9\times10^{11}$ & 1200 &  700 & 2200 \\
    3 & $9.9\times10^{11}$ & 1200 & -700 & 2200 \\
    6 & $1.2\times10^{11}$ & 1200 &  700 & 2200 \\
    6 & $1.2\times10^{11}$ & 1200 & -700 & 2200 \\

    \hline\hline

    \end{tabular}
\end{table}

\begin{figure}[!htp]
    \centering
    \begin{subfigure}[b]{0.48\textwidth}
        \centering
        \includegraphics[width=\linewidth]{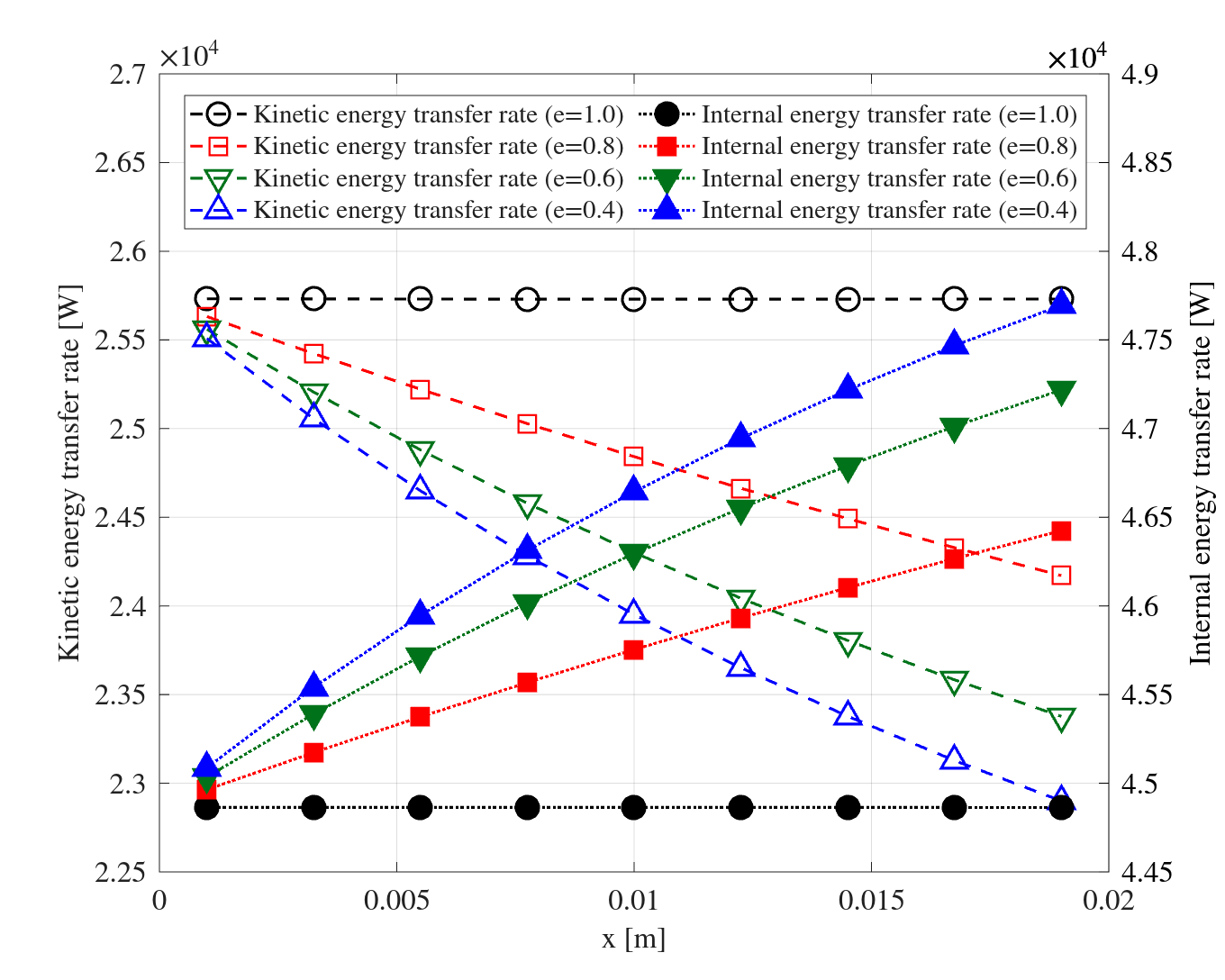}
        \caption{Kinetic and internal energy}
        \label{fig:energy}
    \end{subfigure}
    \hfill
        \begin{subfigure}[b]{0.48\textwidth}
        \centering
        \includegraphics[width=\linewidth]{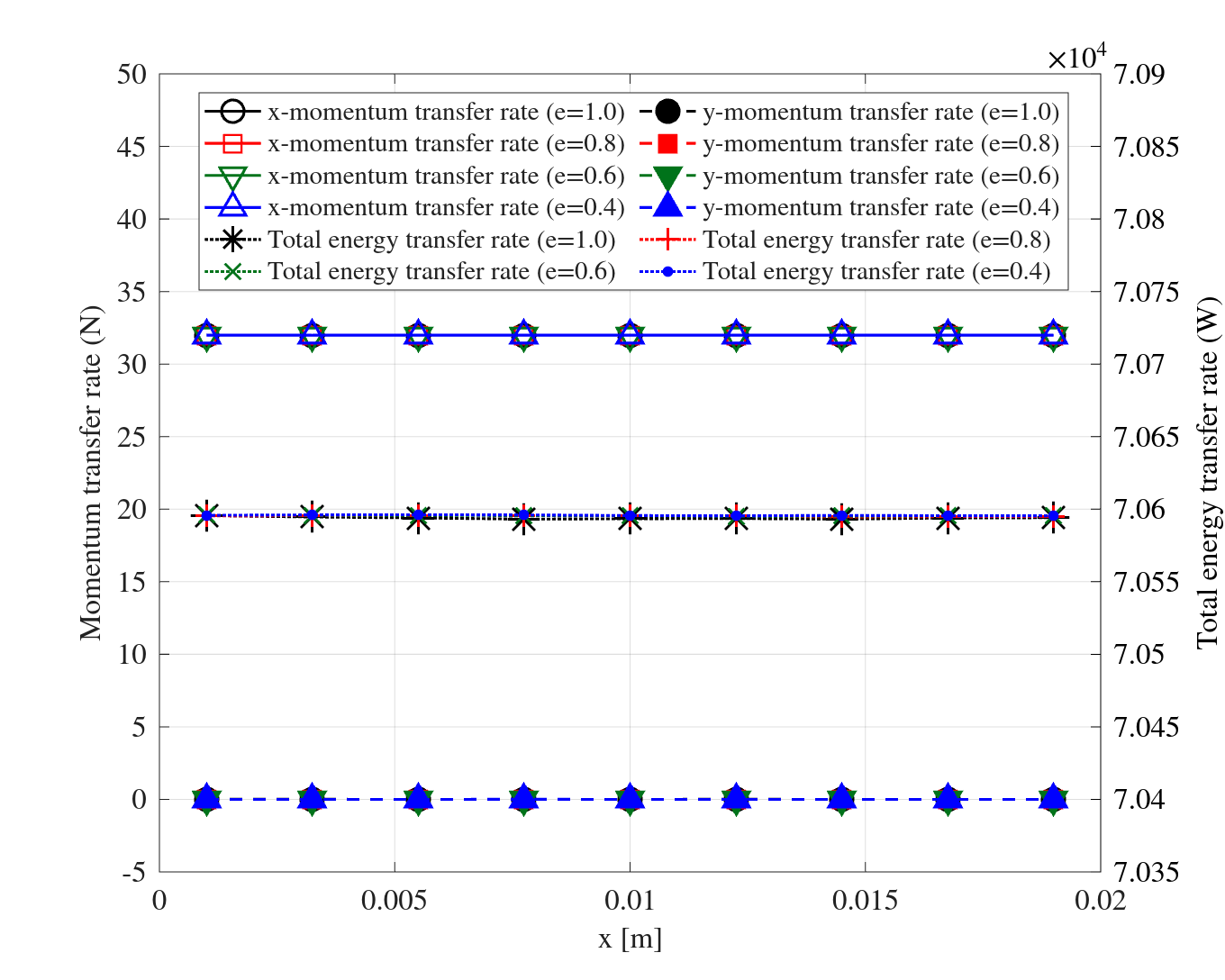}
        \caption{x- and y-momentum and total energy}
        \label{fig:momentum}
    \end{subfigure}
    \caption{Momentum and energy transfer rates across the channel.}
    \label{fig:verifi_HS_fig}
\end{figure}

% 4.1.1.2. Discussion of the momentum and energy conservation
Fig.~\ref{fig:verifi_HS_fig}(\subref{fig:energy}) shows the x-direction transfer rates of kinetic and internal energy carried by alumina particles at nine cross sections along the channel. Open symbols denote the kinetic energy transfer rate, while filled symbols denote the internal energy transfer rate. For elastic collisions ($e=1.0$), both transfer rates remain constant along the channel because the collisions neither dissipate kinetic energy nor increase the particles' internal energy. For inelastic collisions ($e<1.0$), the kinetic energy transfer rate decreases downstream, and the decrease is greater at lower coefficients of restitution. The internal energy transfer rate increases by approximately the same amount, reflecting the conversion of dissipated kinetic energy into internal energy. Fig.~\ref{fig:verifi_HS_fig}(\subref{fig:momentum}) shows the momentum transfer rates across the same planes, with open symbols denoting the x-component and filled symbols denoting the y-component. The total energy transfer rate is the sum of the kinetic and internal energy transfer rates. The transfer rates of x-momentum, y-momentum, and total energy remain nearly constant across the nine planes for all coefficients of restitution, with a maximum relative variation of 0.003\%. At steady state, the x-momentum and total energy transfer rates should remain constant across the planes because HS collisions conserve momentum and total energy, while specular wall reflections preserve energy and x-momentum. Under the symmetric inflow conditions, opposing y-direction wall impulses cancel on average. Therefore, the nearly constant transfer rates confirm that the HS collision model has been implemented correctly with respect to the conservation of momentum and total energy.

\section{Results and Discussion}
\label{sec:Result and discussion}
\subsection{Flow conditions for the SRM exhaust plume}
\label{subsec:Flow conditions for the SRM exhaust plume}
%5.1.1.1 Description of computational domain and free-stream conditions
\begin{figure}[!htp]
    \centering
    \includegraphics[width=0.7\linewidth]{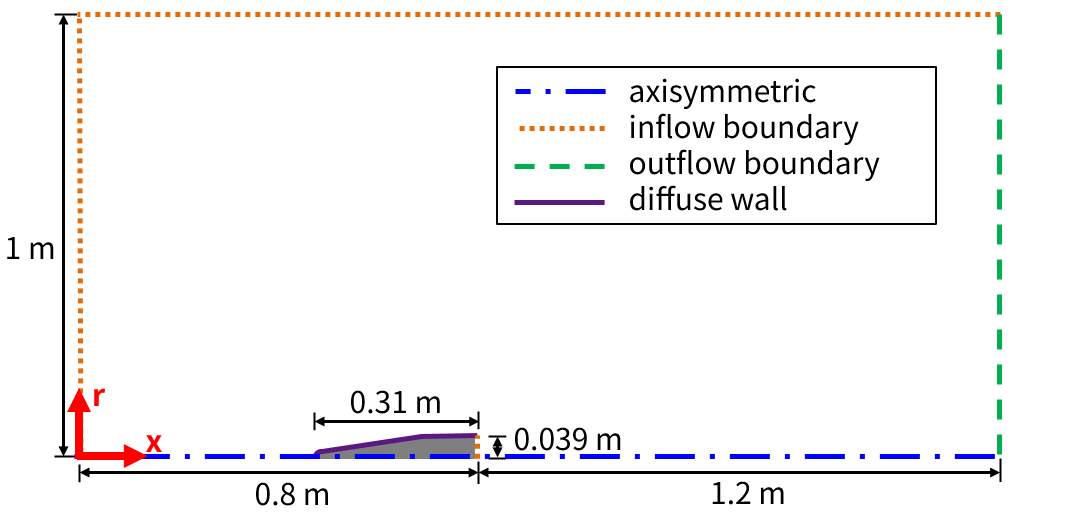}
    \caption{Computational domain and boundary conditions for the SRM exhaust plume.}
    \label{fig:domain for SRM}
\end{figure}

\begin{table}[h]
    \centering
    \caption{Free-stream gas conditions at 114 km altitude.}
    \label{tab:free stream gas}
    \begin{tabular}{ccccc}
        \hline \hline
        $n_{\mathrm{N_{2},\infty}}\;[\mathrm{m^{-3}}]$
        & $n_{\mathrm{O_{2},\infty}}\;[\mathrm{m^{-3}}]$
        & $n_{\mathrm{O,\infty}}\;[\mathrm{m^{-3}}]$
        & $U_{g,\infty}\;[\mathrm{m/s}]$
        & $T_{g,\infty}\;[\mathrm{K}]$ \\
        \hline
        $6.18\times10^{17}$ & $1.21\times10^{17}$ & $8.71\times10^{16}$ & 4590 & 289 \\
        \hline \hline
    \end{tabular}
\end{table}

The exhaust plume from the STAR-27 SRM at an altitude of 114 km is analyzed\cite{burt2007high,anfimov1993analysis}. Fig.~\ref{fig:domain for SRM} shows the 2D axisymmetric computational domain, which extends 2 m in the axial direction and 1 m in the radial direction. The rocket geometry is scaled down by a factor of 10 to reduce computational cost, and its surface is treated as a diffusely reflecting wall at 300 K with full thermal accommodation\cite{burt2007high}. Atmospheric gas enters normal to the left boundary while flowing parallel to the top boundary under the free-stream conditions listed in Table~\ref{tab:free stream gas}. The atmospheric species number densities $n_{\mathrm{N_2},\infty}$, $n_{\mathrm{O_2},\infty}$, and $n_{\mathrm{O},\infty}$, along with the free-stream gas temperature $T_{g,\infty}$, are obtained from NRLMSIS-2.0, while the free-stream velocity magnitude $U_{g,\infty}$ is set equal to the flight speed of STAR-27\cite{emmert2021nrlmsis,anfimov1993analysis}.

%5.1.1.2. Description of gas and solid flow conditions at the nozzle exit and numerical setup

\begin{table}[!htp]
    \centering
    \caption{Combustion gas conditions at the nozzle exit.}
    \label{tab:Combustion_gas_inflow_conditions}
    \begin{tabular}{ccccc}
        \hline \hline
        $n_{\mathrm{H_2}}\;[\mathrm{m^{-3}}]$
        & $n_{\mathrm{N_2}}\;[\mathrm{m^{-3}}]$
        & $n_{\mathrm{CO}}\;[\mathrm{m^{-3}}]$
        & $U_g\;[\mathrm{m/s}]$
        & $T_g\;[\mathrm{K}]$ \\
        \hline
        $1.388\times10^{23}$ & $1.132\times10^{23}$ & $1.132\times10^{23}$ & 3113 & 1433 \\
        \hline \hline
    \end{tabular}
\end{table}

Combustion gas and alumina particles enter the computational domain through the nozzle exit. The inflow properties of the combustion gas and alumina particles are assumed to be uniform across the nozzle exit plane except for their radial velocities. To ensure that the flow angle at the nozzle lip matches the nozzle half-angle of 17.2$^\circ$, the radial velocities of the combustion gas and alumina particles increase linearly with radial position\cite{burt2007high,anfimov1993analysis}. The combustion gas consists of $\mathrm{H_2}$, $\mathrm{N_2}$, and $\mathrm{CO}$, and the number densities of these species, gas temperature $T_g$, and axial velocity $U_g$ at the nozzle exit are listed in Table~\ref{tab:Combustion_gas_inflow_conditions}\cite{burt2007high,anfimov1993analysis}. Alumina particles account for 30\% of the total exhaust mass at the nozzle exit, and their mass-based size distribution is described by the log-normal probability density function $\gamma(D)$, given by\cite{carlotti2021experimental,hermsen1981aluminum}
\begin{equation}
    \gamma(D) = \frac{1}{D s \sqrt{2\pi}} \exp\left[ -\frac{1}{2} \left( \frac{\ln(D/D_m)}{s} \right)^{2} \right],
    \label{eq:size_distribution}
\end{equation}
where $s$ is the standard deviation of $\ln(D/D_m)$ and $D_m$ is the mass-median diameter of the distribution. Hermsen’s empirical correlation is used to estimate the mass-median diameter, $D_m$, based on the nozzle geometry, propellant composition, and combustion-chamber operating conditions\cite{bernigaud2026impact, hermsen1981aluminum}. The parameter $s$ is set to 0.92\cite{bernigaud2026impact, hermsen1981aluminum}. For a specified number of size classes, the continuous distribution $\gamma(D)$ is discretized using Lloyd’s algorithm\cite{bernigaud2026impact,lloyd1982least}. For each size class, the representative diameter is set to the mass-weighted mean diameter over its corresponding interval, and the interval boundaries are updated to the midpoints between adjacent representative diameters. These steps are repeated until the representative diameters converge. Integrating $\gamma(D)$ over the final diameter interval of each size class yields its mass fraction, which is then used to calculate the corresponding number density. The nozzle-exit velocities and temperatures of the alumina particles are estimated using the Stokes number, $St$, defined as follows:
\begin{equation}
    St = \frac{\tau_p}{\tau_f},
    \label{eq:St_eq}
\end{equation}
where $\tau_p$ is the relaxation time of an alumina particle and $\tau_f$ is the characteristic flow time. Assuming that alumina particles with a diameter of $1~\mathrm{\mu m}$ closely follow the gas flow, $St$ is set to 0.001 for these particles\cite{shimada2006computational}. The $St$ values for alumina particles of other sizes are then scaled in proportion to the square of their diameters under the Stokes-drag assumption\cite{brandt2022particle}. The axial velocity $U_s$ and temperature $T_s$ at the nozzle exit for each size class are estimated as follows\cite{crowe2005multiphase}:
\begin{equation}
    U_s = \frac{U_g}{1+St},
    \label{eq:solid_axial_velocity}
\end{equation}
\begin{equation}
    T_s = T_g +(T_c-T_g) \frac{St}{1+St},
    \label{eq:solid_temperature}
\end{equation}
where $T_c$ is the gas temperature in the combustion chamber, estimated at 3530 K\cite{bernigaud2026impact}. These relations assume that the ratios $U_s/U_g$ and $(T_c-T_s)/(T_c-T_g)$ remain constant along the nozzle. These simplified estimates, together with the assumption that the inflow properties of the gas and alumina particles are radially uniform except for their radial velocities, may limit the accuracy of plume predictions. Nevertheless, this estimation procedure provides a consistent basis for assigning size-dependent inlet velocities and temperatures to the alumina particles in the present study of solid–solid collision effects. The computational domain is discretized into approximately 1.5 million square cells of varying sizes based on the local degree of rarefaction, and the time step is set to $1\times10^{-9}$ s. Approximately 30 million computational gas particles and 20 million computational solid particles are used, and flow properties are sampled for 2 million time steps after steady state is reached.

\subsection{Effects of gas–solid and solid–solid interactions}
\label{subsec:Effects of gas-solid and solid-solid interactions}
% 5.2.1.1. Description of test case
\begin{table*}[!htp]
    \centering
    \caption{Alumina particle inflow conditions at the nozzle exit for case A.}
    \label{tab:A_conditions}
    \newcolumntype{L}{>{\centering\arraybackslash\hsize=0.8\hsize}X}
    \newcolumntype{C}{>{\centering\arraybackslash\hsize=1.1\hsize}X}
    \newcolumntype{N}{>{\centering\arraybackslash\hsize=1.5\hsize}X}
    \begin{tabularx}{\linewidth}{LLLL|CNCC}
    
    \hline\hline

    \multicolumn{4}{c|}{\multirow{2}{*}[-4pt]{Case A-1 (gas only)}} &
    \multicolumn{4}{c}{\rule{0pt}{3ex}Case A-2 and A-3 (gas-solid interaction)} \\
    \multicolumn{4}{c|}{} &
    \multicolumn{4}{c}{\small
        \renewcommand{\arraystretch}{0.75}%
        \begin{tabular}{@{}l@{}}
            A-2: \textit{without} solid-solid collisions \\[-2pt]
            A-3: \textit{with} solid-solid collisions
        \end{tabular}} \\[10pt]
        \hline\hline

    $D_l$ [$\mu$m] & $n_s$ [m$^{-3}$] & $U_s$ [m/s] & $T_s$ [K] &
    $D_l$ [$\mu$m] & $n_s$ [m$^{-3}$] & $U_s$ [m/s] & $T_s$ [K] \\
    \hline

    -- & -- & -- & -- & 1.17  & $3.716 \times 10^{11}$ & 3109 & 1436 \\
    -- & -- & -- & -- & 2.53  & $3.326 \times 10^{10}$ & 3093 & 1446 \\
    -- & -- & -- & -- & 4.20  & $5.618 \times 10^{9}$  & 3059 & 1469 \\
    -- & -- & -- & -- & 6.48  & $1.111 \times 10^{9}$  & 2987 & 1518 \\
    -- & -- & -- & -- & 9.86  & $2.143 \times 10^{8}$  & 2837 & 1619 \\
    -- & -- & -- & -- & 15.53 & $3.432 \times 10^{7}$  & 2508 & 1841 \\
    -- & -- & -- & -- & 27.74 & $3.359 \times 10^{6}$  & 1759 & 2346 \\

    \hline\hline
    \end{tabularx}
\end{table*}
Three cases are considered to examine the effects of gas–solid and solid–solid interactions on the SRM exhaust plume. Case A-1 contains only atmospheric gas and combustion gas, whereas case A-2 includes alumina particles coupled to the combustion gas through the Burt–GSS hybrid model, without solid–solid collisions. Case A-3 additionally accounts for solid–solid collisions using the HS model with $e=0.8$. In cases A-2 and A-3, the alumina particle size distribution with $D_m=3.19~\mu\mathrm{m}$ is represented by seven size classes. The corresponding representative diameters $D_l$, number densities $n_s$, temperatures $T_s$, and axial velocities $U_s$ are listed in Table~\ref{tab:A_conditions}.

% 5.2.1.2. Comparison gas–solid flow versus gas-only flow
\begin{figure}[!htp]
    \centering
    \begin{subfigure}[b]{0.48\textwidth}
        \centering
        \includegraphics[width=\linewidth]{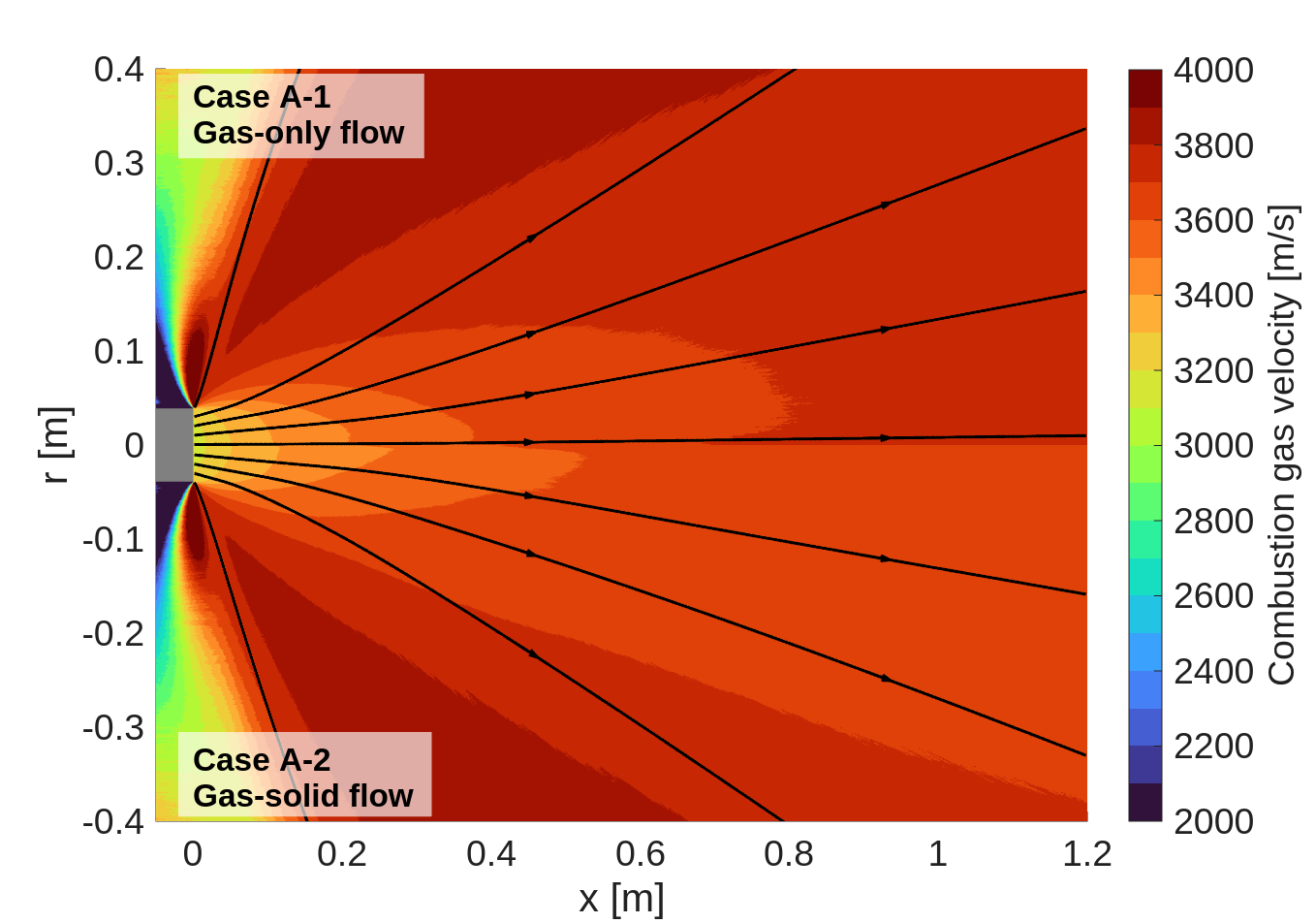}
        \caption{Velocity with streamlines}
        \label{fig:gas vel}
    \end{subfigure}
    \hfill
        \begin{subfigure}[b]{0.48\textwidth}
        \centering
        \includegraphics[width=\linewidth]{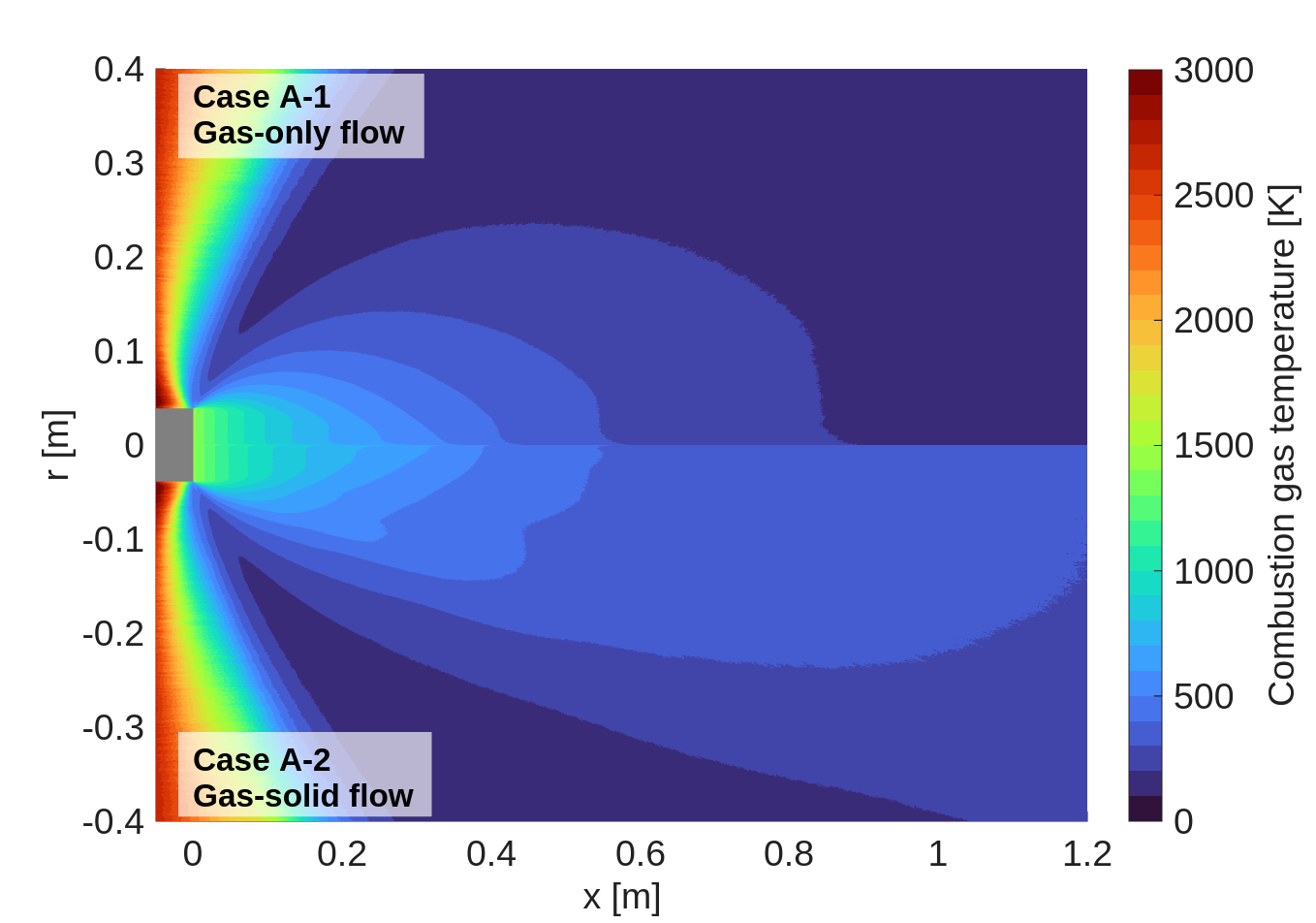}
        \caption{Temperature}
        \label{fig:gas temp}
    \end{subfigure}
    \caption{Combustion gas velocity and temperature contours.}
    \label{fig:Gas contour}
\end{figure}
\begin{figure}
    \centering
    \includegraphics[width=0.48\linewidth]{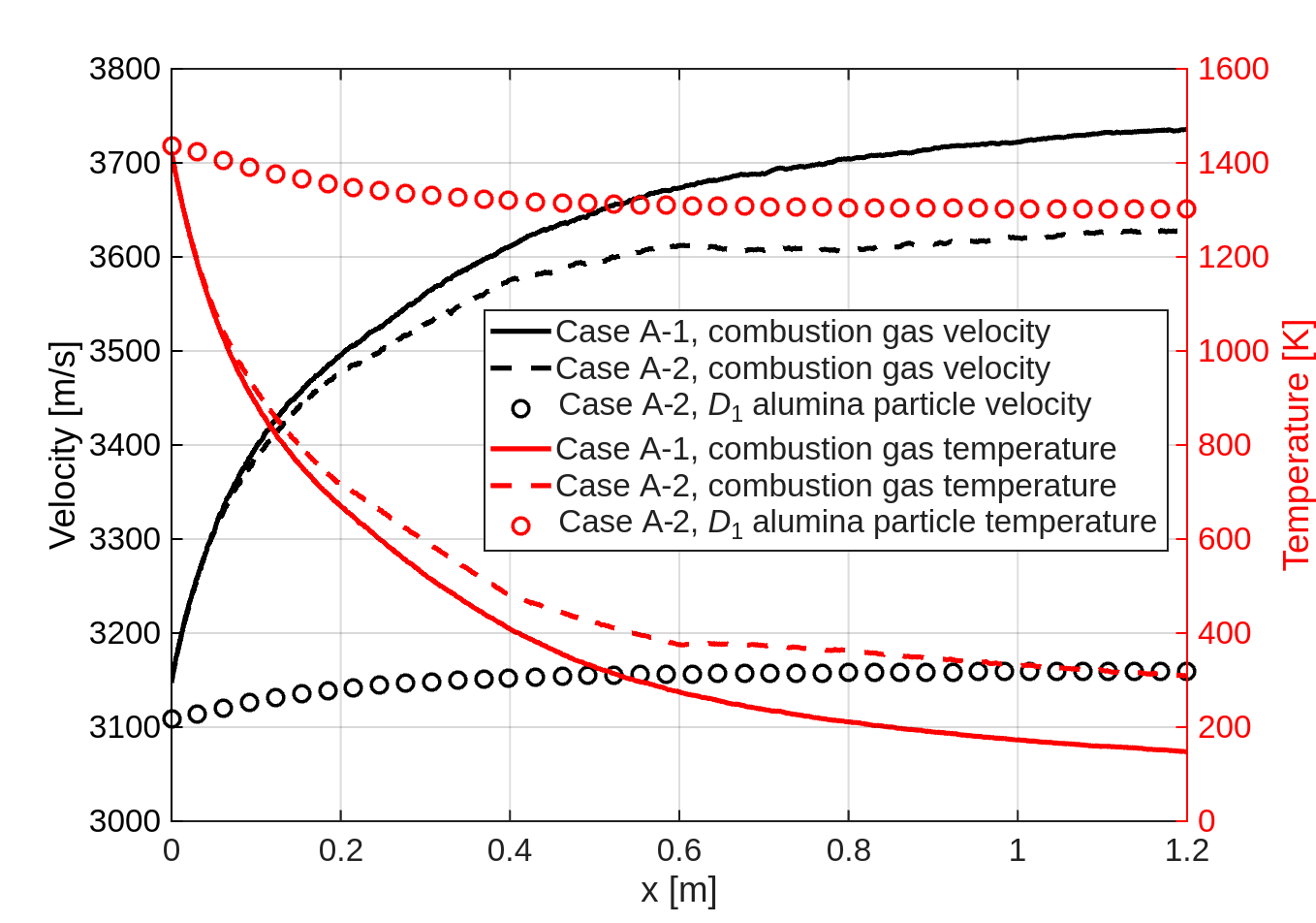}
    \caption{Centerline velocity and temperature profiles of the combustion gas and $D_1$ alumina particles.}
    \label{fig:A_center}
\end{figure}
Fig.~\ref{fig:Gas contour} shows contours of the combustion gas velocity and temperature. The upper half shows the gas-only flow in case A-1, while the lower half shows the gas–solid coupled flow in case A-2, without solid–solid collisions. The combustion-gas streamlines in Fig.~\ref{fig:Gas contour}(\subref{fig:gas vel}) bend radially outward; those originating near the nozzle lip form larger angles with the centerline than those originating nearer the axis. The radial separation between the streamlines increases downstream, indicating radial expansion of the plume. In both cases, the combustion-gas velocity increases and its temperature decreases downstream. Tables~\ref{tab:free stream gas} and \ref{tab:Combustion_gas_inflow_conditions} show that the total combustion-gas number density and temperature exceed their free-stream values by factors of approximately $4.4\times10^5$ and 5, respectively, producing a large pressure difference. The resulting pressure difference drives plume expansion, which accelerates and cools the combustion gas. Case A-2 exhibits lower combustion gas velocity and higher temperature than case A-1, indicating that the presence of alumina particles reduces the acceleration and cooling of the combustion gas. To examine the interactions between the combustion gas and alumina particles, Fig.~\ref{fig:A_center} compares the centerline velocity and temperature profiles of both the combustion gas and the smallest $D_1$ alumina particles. This size class is selected because its $U_s$ and $T_s$ values at the nozzle exit are close to the combustion-gas values $U_g$ and $T_g$, respectively, as listed in Tables~\ref{tab:A_conditions} and \ref{tab:Combustion_gas_inflow_conditions}. This similarity allows comparison of downstream changes in the two phases. Black and red denote velocity and temperature, respectively. The combustion gas in cases A-1 and A-2 is represented by solid and dashed lines, respectively, while the $D_1$ alumina particles in case A-2 are represented by open circles. Compared with the combustion gas, the $D_1$ alumina particles exhibit a smaller increase in velocity and a smaller decrease in temperature downstream. Interactions with the faster and colder combustion gas accelerate and cool the alumina particles, but their relatively high inertia and heat capacity limit how rapidly their velocity and temperature change. Compared with case A-1, the combustion gas in case A-2, where it interacts with alumina particles, exhibits a smaller increase in velocity and a smaller decrease in temperature. Momentum transfer from the combustion gas to the slower alumina particles limits combustion gas acceleration, while heat transfer from the hotter alumina particles to the combustion gas reduces combustion gas cooling. The combustion gas velocity and temperature profiles in case A-2 exhibit statistical fluctuations because computational gas particles undergo stochastic reflections from computational solid particles in Burt’s model\cite{burt2004development}. The larger $D_2$-$D_7$ alumina particles also reduce combustion-gas acceleration and cooling because they enter the plume at lower velocities and higher temperatures than the combustion gas (Tables~\ref{tab:A_conditions} and \ref{tab:Combustion_gas_inflow_conditions}).

% 5.2.1.3. Comparison of solid dispersion of solid collision versus no solid collision
\begin{figure}[t]
    \centering
    \begin{subfigure}[t]{0.48\textwidth}
        \centering
        \includegraphics[
            width=\linewidth,
          keepaspectratio,
         trim=15 5 10 5,
          clip
        ]{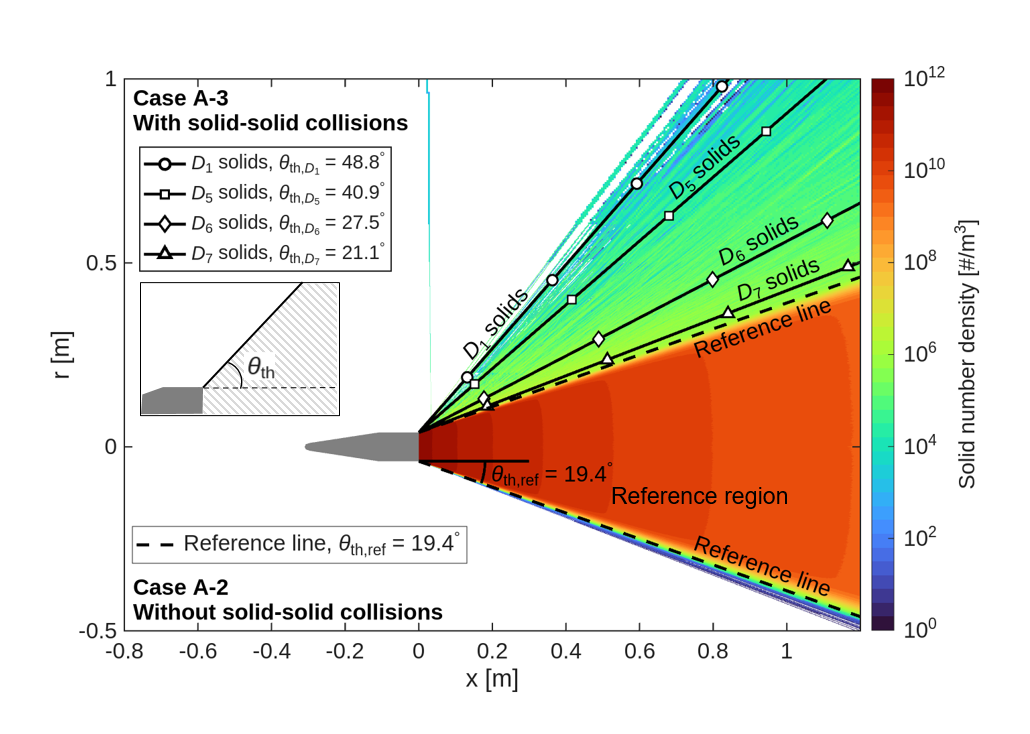}
        \caption{Solid number density contours and dispersion angles}
        \label{fig:sol_nrho_A}
    \end{subfigure}
    \hfill
    \begin{subfigure}[t]{0.48\textwidth}
        \centering
        \includegraphics[
            width=\linewidth,
          keepaspectratio,
         trim=15 5 10 5,
          clip
        ]{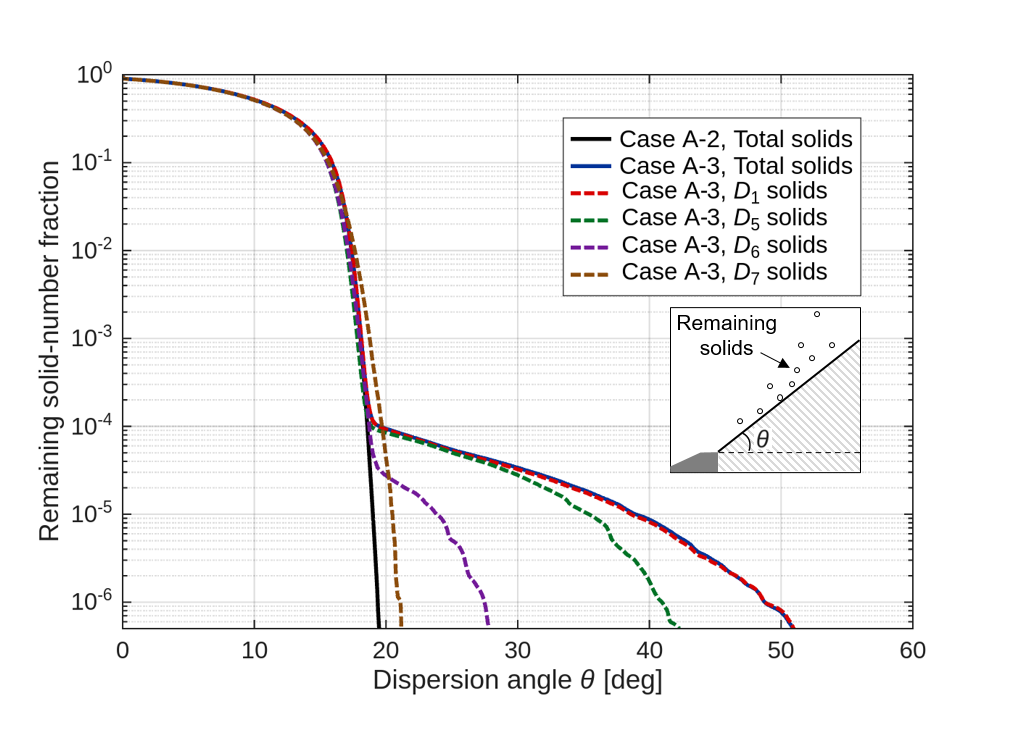}
        \caption{Remaining solid-number fraction versus dispersion angle}
        \label{fig:sol_angle_A}
    \end{subfigure}
    \caption{Alumina particle dispersion with and without solid–solid collisions.}
    \label{fig:Solid_dispersion_A}
\end{figure}
Fig.~\ref{fig:Solid_dispersion_A} compares alumina particle dispersion in case A-2 without solid–solid collisions and case A-3 with solid–solid collisions. Fig.~\ref{fig:Solid_dispersion_A}(\subref{fig:sol_nrho_A}) shows the solid number density contours for case A-2 in the lower half and case A-3 in the upper half. In the lower half, a reference line extending from the nozzle lip bounds a region containing $99.9999\%$ of the total alumina particle population in case A-2. The angle $\theta_{\mathrm{th,ref}}$ between the reference line and a line parallel to the x-axis through the nozzle lip is $19.4^\circ$. This angle exceeds the nozzle half-angle of $17.2^\circ$, which is prescribed as the alumina particle flow angle at the nozzle lip, indicating that interactions with the expanding combustion gas broaden alumina particle dispersion in case A-2. The reference line is mirrored in the upper half to compare alumina particle dispersion between cases A-2 and A-3. Within the reference region, the solid number density contours are similar between cases A-2 and A-3. This indicates that collision-induced deflections in case A-3 do not substantially alter the local alumina particle number density within the reference region under the present flow conditions. In the upper half, the dispersion of alumina particles in case A-3 extends beyond the reference region. The black lines labeled $D_1$, $D_5$, $D_6$, and $D_7$ bound the corresponding size-class dispersion regions at the same $99.9999\%$ threshold as the reference line. The dispersion angle decreases with increasing alumina particle size: $\theta_{\mathrm{th},D_1}=48.8^\circ$, $\theta_{\mathrm{th},D_5}=40.9^\circ$, $\theta_{\mathrm{th},D_6}=27.5^\circ$, and $\theta_{\mathrm{th},D_7}=21.1^\circ$. Variations in dispersion angle among the alumina particle size classes arise from differences in particle mass and in the pre-collision relative velocities of colliding alumina particles. Eqs.~(\ref{eq:post_collision_velocity_i}) and (\ref{eq:post_collision_velocity_j}) show that the collision-induced velocity change of each alumina particle is proportional to its mass-ratio term and the pre-collision relative velocity of the colliding pair. For each colliding alumina particle, the mass-ratio term approaches unity when it is much lighter than its collision partner and zero when it is much heavier. For a collision between $D_1$ and $D_7$ alumina particles, the mass-ratio term is $m_7/(m_1+m_7)\approx1$ for the $D_1$ particle, but only $m_1/(m_1+m_7)\approx7.5\times10^{-5}$ for the $D_7$ particle. This small mass-ratio term limits the collision-induced velocity change of the $D_7$ alumina particle. For a pair of colliding alumina particles, the pre-collision relative velocity reflects the difference between their $U_s$ values across size classes, as listed in Table~\ref{tab:A_conditions}. For example, $\Delta U_s$ is $1350\,\mathrm{m/s}$ for $D_1$–$D_7$ alumina particle pairs and $749\,\mathrm{m/s}$ for $D_6$–$D_7$ pairs. This larger difference contributes to a greater collision-induced velocity change for the $D_1$ particle in a $D_1$–$D_7$ collision than for the $D_6$ particle in a $D_6$–$D_7$ collision. Together, these mass and axial-velocity differences produce larger collision-induced velocity changes for smaller alumina particles, resulting in greater dispersion angles. Fig.~\ref{fig:Solid_dispersion_A}(\subref{fig:sol_angle_A}) shows the remaining solid-number fraction of alumina particles as a function of dispersion angle. At a given angle, the remaining fraction gives the proportion of the total alumina particle population with dispersion angles greater than that angle; thus, a value of $10^{-6}$ indicates that $99.9999\%$ of the alumina particles have dispersion angles less than that angle. Solid lines show the remaining solid-number fractions of the total alumina particle populations in cases A-2 and A-3, while dashed lines show the corresponding fractions for size classes $D_1$, $D_5$, $D_6$, and $D_7$ in case A-3. For the total alumina particle population, case A-3 shows substantially larger dispersion angles than case A-2 at remaining fractions of $10^{-4}$ or less, indicating that the difference occurs in the high-angle tail, which comprises approximately $0.01\%$ or less of the population. These results show that, although solid–solid collisions are infrequent, a single solid–solid collision can significantly alter the trajectories of the alumina particles involved. The size-class profiles in case A-3 show distinct trends in dispersion angle as the remaining solid-number fraction decreases. The sharp increases in the $D_1$, $D_5$, and $D_6$ profiles indicate that solid–solid collisions redirect a small fraction of alumina particles to larger angles. The terminal dispersion angles of these profiles decrease with increasing alumina particle size. By contrast, the dispersion angle for $D_7$ alumina particles increases smoothly as the remaining solid-number fraction decreases. This trend indicates that gas–solid interactions, rather than solid–solid collisions, primarily drive the dispersion of $D_7$ alumina particles. Table~\ref{tab:A_conditions} shows that the $D_7$ alumina particles have the lowest $U_s$ among the size classes. They therefore remain in the expanding combustion gas longer, allowing radial drag to produce gradual angular dispersion.

%5.2.1.4 Comparison of gas properties of solid collision versus no solid collision
\begin{figure}
    \centering
    \includegraphics[width=0.48\linewidth]{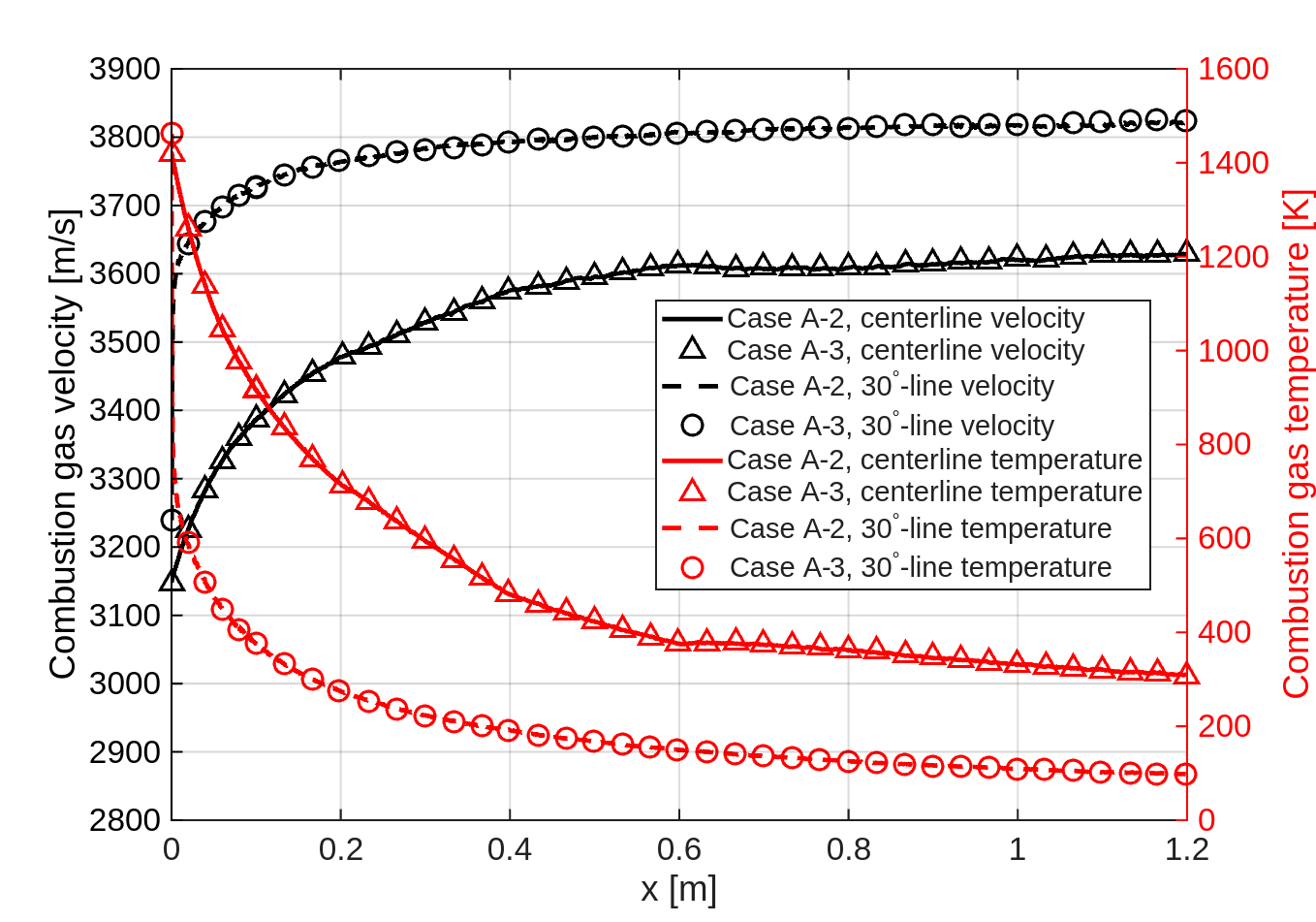}
    \caption{Combustion gas velocity and temperature profiles along the centerline and the $30^\circ$ line.}
    \label{fig:gas center A}
\end{figure}
Fig.~\ref{fig:gas center A} compares combustion gas properties between cases A-2 and A-3 along the centerline and a line at a dispersion angle of $30^\circ$. As shown in Fig.~\ref{fig:Solid_dispersion_A}(\subref{fig:sol_nrho_A}), solid–solid collisions extend the dispersion of alumina particles beyond $30^\circ$ in case A-3, whereas no alumina particles in case A-2 reach this angle. Solid lines and open triangles denote centerline profiles, whereas dashed lines and open circles denote profiles along the $30^\circ$ line. In both cases, the combustion gas velocity increases and its temperature decreases downstream along both lines. The combustion gas velocity is higher and its temperature is lower along the $30^\circ$ line than along the centerline because the gas expands into the low-pressure atmosphere. However, the combustion gas velocity and temperature profiles are nearly identical in cases A-2 and A-3 along both lines. Along the centerline, Fig.~\ref{fig:Solid_dispersion_A}(\subref{fig:sol_nrho_A}) shows comparable alumina particle number densities in cases A-2 and A-3, suggesting similar rates of momentum and heat exchange between the combustion gas and alumina particles. Along the $30^\circ$ line, the alumina particle number density in case A-3 is very low, as indicated by Fig.~\ref{fig:Solid_dispersion_A}(\subref{fig:sol_nrho_A}). Thus, interactions between the combustion gas and alumina particles are negligible along the $30^\circ$ line in both cases. Although solid–solid collisions have little effect on combustion gas properties under the present conditions, their effect on alumina particle dispersion should be assessed across a wider range of flow conditions.

\subsection{Effects of solid–solid collision parameters}
\label{subsec:Effects of solid–solid collision parameters}
\subsubsection{Coefficient of restitution}
\label{subsec:Coefficient of restitution}
%5.3.1.1. Description of test case and comparison of solid dispersion of different COR
\begin{table}[h]
    \centering
    \caption{Coefficients of restitution for case B.}
    \label{tab:Case set B}
    \begin{tabular}{cc}
        \hline \hline
        Case ID & Coefficient of restitution \\
        \hline
        B-1 & 1.0 \\
        B-2 & 0.8 \\
        B-3 & 0.6 \\
        B-4 & 0.4 \\
        \hline \hline
    \end{tabular}
\end{table}
\begin{figure}[t]
    \centering

    \begin{subfigure}[t]{0.48\textwidth}
        \centering
        \includegraphics[
            width=\linewidth,
          keepaspectratio,
         trim=15 5 10 5,
          clip
        ]{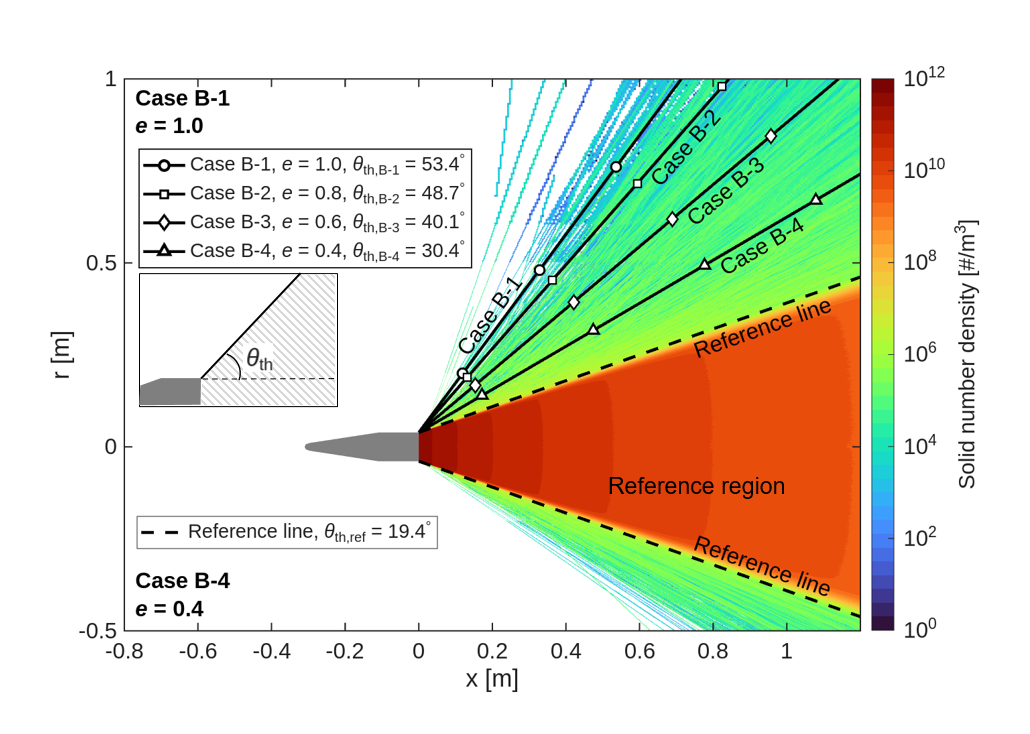}
        \caption{Solid number density contours and dispersion angles}
        \label{fig:sol_nrho_B}
    \end{subfigure}
    \hfill
    \begin{subfigure}[t]{0.48\textwidth}
        \centering
        \includegraphics[
            width=\linewidth,
          keepaspectratio,
         trim=15 5 10 5,
          clip
        ]{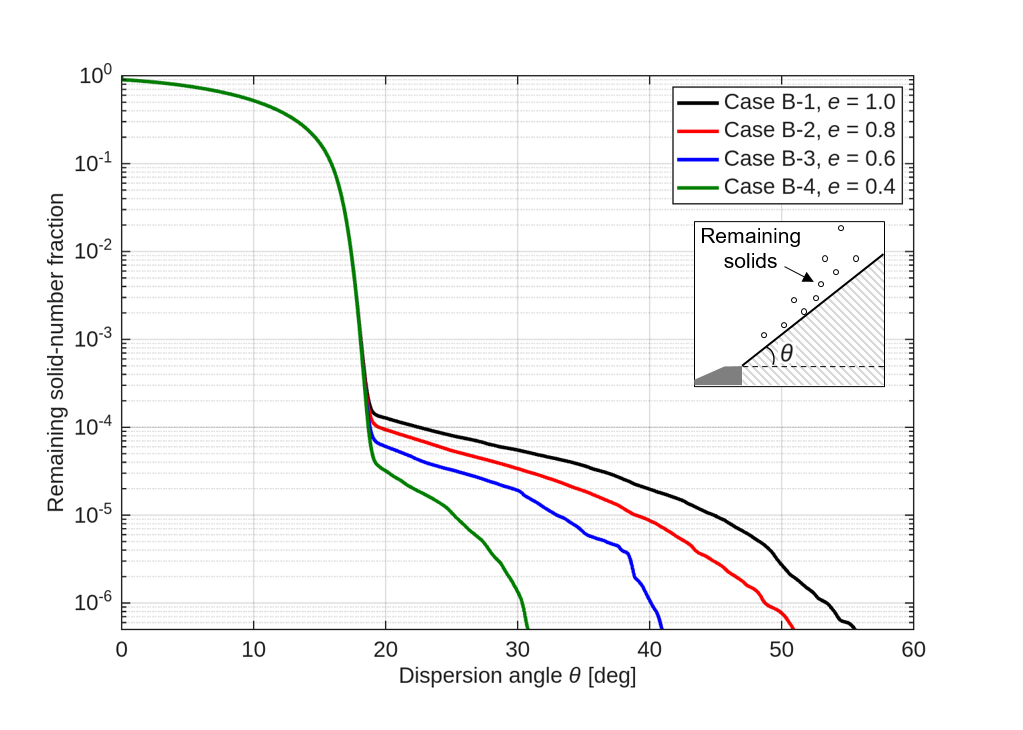}
        \caption{Remaining solid-number fraction versus dispersion angle}
        \label{fig:sol_angle_B}
    \end{subfigure}
    \caption{Alumina particle dispersion for different coefficients of restitution.}
    \label{fig:Solid_dispersion_B}
\end{figure}
The coefficient of restitution, $e$, relates the pre- and post-collision normal and tangential components of the relative velocity between a pair of colliding alumina particles, as expressed in Eqs.~(\ref{eq:relative_velocity_n}) and (\ref{eq:relative_velocity_t}). The lack of an experimentally determined value of $e$ for the present conditions motivates an assessment of the sensitivity of alumina particle dispersion to $e$. Four cases with different values of $e$ are considered, as summarized in Table~\ref{tab:Case set B}. All other conditions are identical to those used for case A-3 in Section~\ref{subsec:Effects of gas-solid and solid-solid interactions}. Fig.~\ref{fig:Solid_dispersion_B} shows the resulting alumina particle dispersion. Fig.~\ref{fig:Solid_dispersion_B}(\subref{fig:sol_nrho_B}) shows the solid number density contours for case B-1 in the upper half and case B-4 in the lower half. The black lines labeled B-1, B-2, B-3, and B-4 mark the dispersion boundaries for their respective cases; the case A-2 reference line is included for comparison. The dispersion angle decreases as $e$ decreases: $\theta_{\mathrm{th,B-1}}=53.4^\circ$, $\theta_{\mathrm{th,B-2}}=48.7^\circ$, $\theta_{\mathrm{th,B-3}}=40.1^\circ$, and $\theta_{\mathrm{th,B-4}}=30.4^\circ$. From Eq.~(\ref{eq:post_collision_velocity_i}), the post-collision velocity of alumina particle $i$, $\vec{u}_{i}^{*}$, can be expressed in terms of the center-of-mass velocity of the colliding pair, $\vec{u}_{\mathrm{cm}}$, as $\vec{u}_{i}^{*} = \vec{u}_{\mathrm{cm}} + e \frac{m_{j}}{m_{i} + m_{j}} \left( -\vec{u}_{r,ij,n} + \vec{u}_{r,ij,t} \right)$. Thus, as $e$ decreases, the post-collision velocity vector $\vec{u}_{i}^{*}$ shifts toward $\vec{u}_{\mathrm{cm}}$, limiting the angular spreading of the alumina particles and reducing their dispersion angles. Fig.~\ref{fig:Solid_dispersion_B}(\subref{fig:sol_angle_B}) shows the remaining solid-number fraction of the alumina particles in each case as a function of dispersion angle. In all cases, the dispersion angle increases sharply as the remaining solid-number fraction decreases to approximately $10^{-4}$. As $e$ decreases, the sharp increase begins at lower remaining solid-number fractions, and the terminal dispersion angle becomes smaller. This trend reflects the shift of $\vec{u}_{i}^{*}$ toward $\vec{u}_{\mathrm{cm}}$ at lower $e$, which reduces the fraction of alumina particles that reach large dispersion angles. The substantial variation in alumina particle dispersion across the tested cases underscores the need for an accurate estimate of $e$.

\subsubsection{Relative velocities and size differences among solid particles}
\label{subsec:Relative velocities and size differences among solid particles}
% 5.3.2.1. Description of test case and comparison of solid dispersion of different size and relative velocity
\begin{table}[t]
    \centering
    \caption{Alumina particle inflow conditions at the nozzle exit for case C.}
    \label{tab:C_conditions}

    \small
    \setlength{\tabcolsep}{5pt}

    \resizebox{\textwidth}{!}{%
    \begin{tabular}{
        cccc | cccc | cccc | cccc
    }

    \hline\hline

    \multicolumn{4}{c|}{Case C-1} &
    \multicolumn{4}{c|}{Case C-2} &
    \multicolumn{4}{c|}{Case C-3} &
    \multicolumn{4}{c}{Case C-4} \\

    \hline

    $D_l$ [$\mu$m] & $n_s$ [m$^-3$] & $U_s$ [m/s] & $T_s$ [K] &
    $D_l$ [$\mu$m] & $n_s$ [m$^-3$] & $U_s$ [m/s] & $T_s$ [K] &
    $D_l$ [$\mu$m] & $n_s$ [m$^-3$] & $U_s$ [m/s] & $T_s$ [K] &
    $D_l$ [$\mu$m] & $n_s$ [m$^-3$] & $U_s$ [m/s] & $T_s$ [K] \\

    \hline

    1.17 & $3.716 \times 10^{11}$ & 3109 & 1436 &
    3.19 & $1.85 \times 10^{10}$ & 3109 & 1436 &
    1.17 & $3.749 \times 10^{11}$ & 3082 & 1436 &
    3.19 & $6.82 \times 10^{10}$ & 3082 & 1454 \\

    2.53 & $3.326 \times 10^{10}$ & 3093 & 1446 &
    3.19 & $1.652 \times 10^{10}$ & 3093 & 1446 &
    2.53 & $3.338 \times 10^{10}$ & 3082 & 1446 &
    - & - & - & - \\

    4.20 & $5.618 \times 10^{9}$ & 3059 & 1469 &
    3.19 & $1.284 \times 10^{10}$ & 3059 & 1469 &
    4.20 & $5.576 \times 10^{9}$ & 3082 & 1469 &
    - & - & - & - \\

    6.48 & $1.111 \times 10^{9}$ & 2987 & 1518 &
    3.19 & $9.325 \times 10^{9}$ & 2987 & 1518 &
    6.48 & $1.077 \times 10^{9}$ & 3082 & 1518 &
    - & - & - & - \\

    9.86 & $2.143 \times 10^{8}$ & 2837 & 1619 &
    3.19 & $6.334 \times 10^{9}$ & 2837 & 1619 &
    9.86 & $1.973 \times 10^{8}$ & 3082 & 1619 &
    - & - & - & - \\

    15.53 & $3.432 \times 10^{7}$ & 2508 & 1841 &
    3.19 & $3.961 \times 10^{9}$ & 2508 & 1841 &
    15.53 & $2.793 \times 10^{7}$ & 3082 & 1841 &
    - & - & - & - \\

    27.74 & $3.359 \times 10^{6}$ & 1759 & 2346 &
    3.19 & $2.209 \times 10^{9}$ & 1759 & 2346 &
    27.74 & $1.917 \times 10^{6}$ & 3082 & 2346 &
    - & - & - & - \\

    \hline\hline

    \end{tabular}%
    }
\end{table}

\begin{figure}[t]
    \centering

    \begin{subfigure}[t]{0.48\textwidth}
        \centering
        \includegraphics[
            width=\linewidth,
          keepaspectratio,
         trim=15 5 10 5,
          clip
        ]{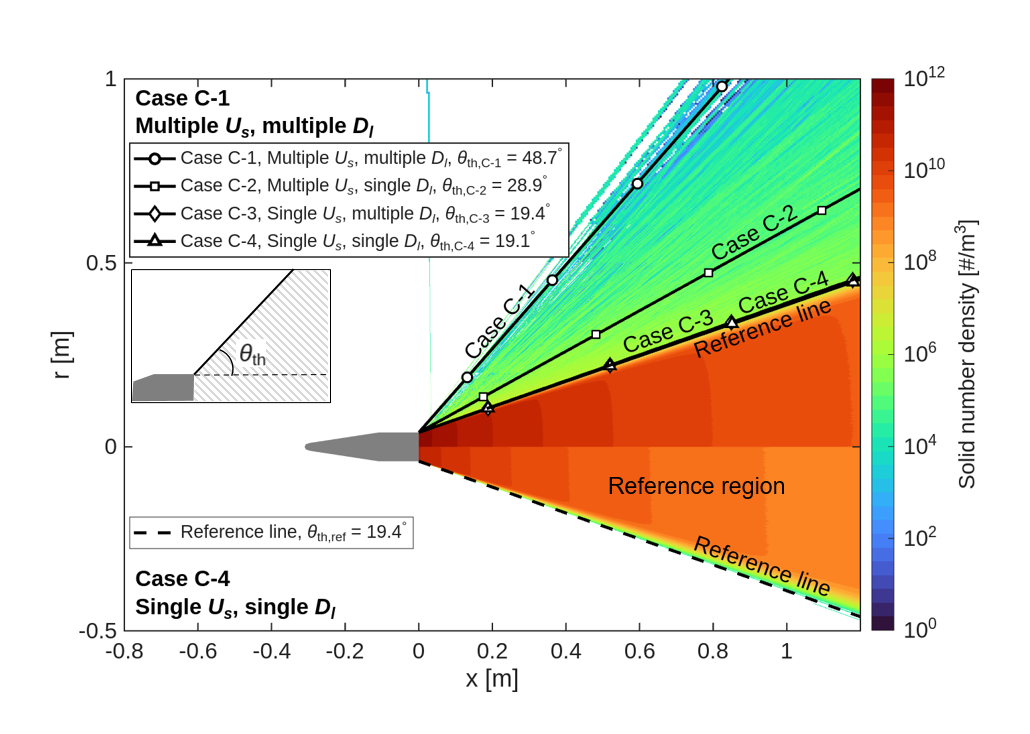}
        \caption{Solid number density contours and dispersion angles}
        \label{fig:sol_nrho_C}
    \end{subfigure}
    \hfill
    \begin{subfigure}[t]{0.48\textwidth}
        \centering
        \includegraphics[
            width=\linewidth,
          keepaspectratio,
         trim=15 5 10 5,
          clip
        ]{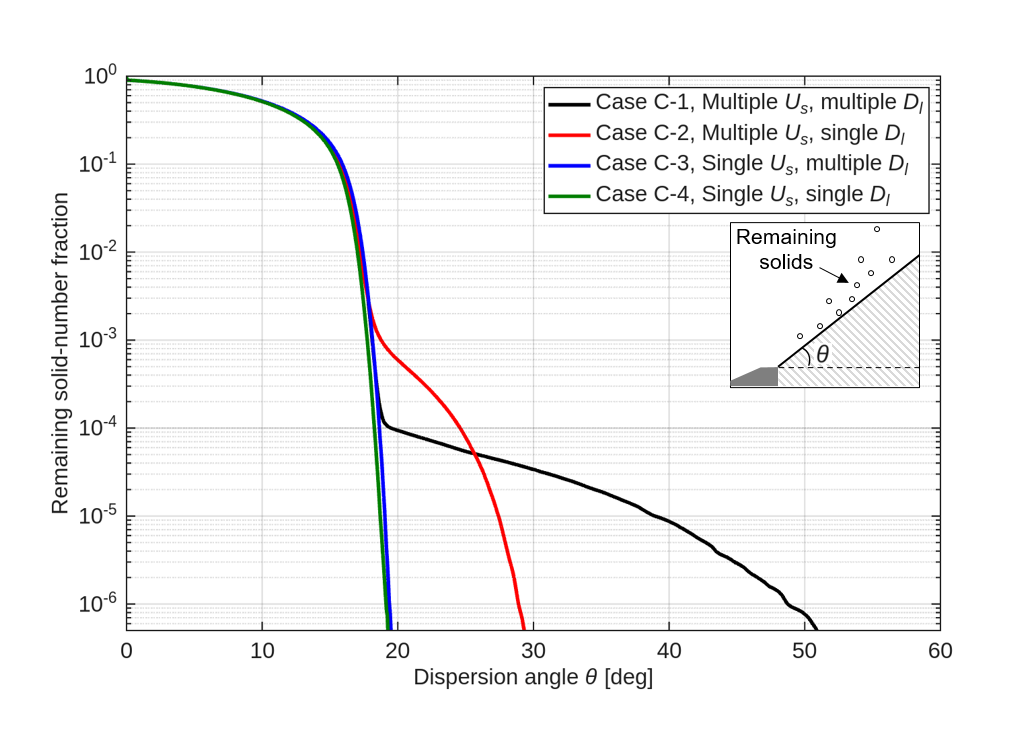}
        \caption{Remaining solid-number fraction versus dispersion angle}
        \label{fig:sol_angle_C}
    \end{subfigure}

    \caption{Alumina particle dispersion for different solid-particle sizes and relative velocities.}
    \label{fig:Solid_dispersion_C}
\end{figure}
Four cases listed in Table~\ref{tab:C_conditions} are used to examine how variations in the representative diameters $D_l$ and axial velocities $U_s$ of the alumina particles at the nozzle exit affect their dispersion, with $D_m$ fixed at $3.19~\mu\mathrm{m}$. Case C-1 uses the same conditions as case A-3 in Section~\ref{subsec:Effects of gas-solid and solid-solid interactions}, including seven alumina particle size classes with different $D_l$ and $U_s$ values. In case C-2, all alumina particles are assigned the same diameter, $D_l=D_m$, while the $U_s$ and $T_s$ values from the corresponding size classes in case C-1 are retained. In case C-3, all size classes are assigned a common value of $U_s$, calculated as $3082~\mathrm{m/s}$ using Eq.~(\ref{eq:solid_axial_velocity}) with the $St$ corresponding to $D_m$, while the $D_l$ and $T_s$ values from the corresponding size classes in case C-1 are retained. Case C-4 consists of a single size class with $D_l=D_m$; its $U_s$ and $T_s$ are calculated using Eqs.~(\ref{eq:solid_axial_velocity}) and (\ref{eq:solid_temperature}), respectively. In cases C-2, C-3, and C-4, the number densities $n_s$ are adjusted to maintain the same mass flow rate of alumina particles as in case C-1. Fig.~\ref{fig:Solid_dispersion_C} compares alumina particle dispersion among the four cases. Fig.~\ref{fig:Solid_dispersion_C}(\subref{fig:sol_nrho_C}) shows the solid number density contours for case C-1 in the upper half and case C-4 in the lower half. Black lines labeled C-1–C-4 mark the dispersion boundaries; the case A-2 reference line is shown for comparison. The dispersion angle in case C-2, $\theta_{\mathrm{th,C-2}}=28.9^\circ$, is smaller than that in case C-1, $\theta_{\mathrm{th,C-1}}=48.7^\circ$. For equal-sized particles in case C-2, the mass-ratio terms in Eqs.~(\ref{eq:post_collision_velocity_i}) and (\ref{eq:post_collision_velocity_j}) are $0.5$, limiting collision-induced velocity changes and contributing to the smaller dispersion angle. The dispersion angles in cases C-3 and C-4, $\theta_{\mathrm{th,C-3}}=19.4^\circ$ and $\theta_{\mathrm{th,C-4}}=19.1^\circ$, are close to the reference angle, $\theta_{\mathrm{th,ref}}=19.4^\circ$. This near agreement indicates that solid–solid collisions have little effect on alumina particle dispersion when all size classes have the same $U_s$. Fig.~\ref{fig:Solid_dispersion_C}(\subref{fig:sol_angle_C}) shows the remaining solid-number fraction versus dispersion angle for each case. In case C-2, the dispersion angle begins to increase at a higher remaining solid-number fraction than in case C-1 but reaches a smaller terminal angle. For classes with lower $U_s$, $n_s$ is higher in case C-2 than in case C-1, increasing the collision frequency and allowing a larger fraction of particles to reach large dispersion angles. However, the mass-ratio terms remain fixed at $0.5$, contributing to the smaller terminal dispersion angle. In cases C-3 and C-4, the dispersion angle increases smoothly as the remaining solid-number fraction decreases, indicating that solid–solid collisions have little effect on alumina particle dispersion. These results indicate that variations in $U_s$ among the alumina particle size classes promote solid–solid collisions, while differences in $D_l$ amplify the resulting trajectory changes, particularly for smaller particles.

\subsubsection{Solid-particle size distribution}
\label{subsec:Solid particle size distribution}
% 5.3.3.1. Descripsion of test case and comparison of solid dispersion of the different solid size distribution
\begin{table}[t]
    \centering
    \caption{Alumina particle inflow conditions at the nozzle exit for case D.}
    \label{tab:D_conditions}

    \begin{tabular}{
        cccc | cccc 
    }

    \hline\hline

    \multicolumn{4}{c|}{Case D-1 ($D_m=3.19~\mu\mathrm{m}$)} &
    \multicolumn{4}{c}{Case D-2 ($D_m=4.25~\mu\mathrm{m}$)} \\

    \hline

    $D_l$ [$\mu$m] & $n_s$ [m$^-3$] & $U_s$ [m/s] & $T_s$ [K] &
    $D_l$ [$\mu$m] & $n_s$ [m$^-3$] & $U_s$ [m/s] & $T_s$ [K] \\

    \hline

    1.17 & $3.716 \times 10^{11}$ & 3109 & 1436 &
    1.56 & $1.522 \times 10^{11}$ & 3105 & 1438 \\

    2.53 & $3.326 \times 10^{10}$ & 3093 & 1446 &
    3.37 & $1.367 \times 10^{10}$ & 3078 & 1457 \\

    4.20 & $5.618 \times 10^{9}$ & 3059 & 1469 &
    5.60 & $2.329 \times 10^{9}$ & 3018 & 1497 \\

    6.48 & $1.111 \times 10^{9}$ & 2987 & 1518 &
    8.64 & $4.687 \times 10^{8}$ & 2897 & 1579 \\

    9.86 & $2.143 \times 10^{8}$ & 2837 & 1619 &
    13.14 & $9.370 \times 10^{7}$ & 2654 & 1742 \\

    15.53 & $3.432 \times 10^{7}$ & 2508 & 1841 &
    20.69 & $1.616 \times 10^{7}$ & 2179 & 2062 \\

    27.74 & $3.359 \times 10^{6}$ & 1759 & 2346 &
    36.96 & $1.837 \times 10^{6}$ & 1315 & 2644 \\

    \hline\hline

    \end{tabular}%
\end{table}
\begin{figure}[t]
    \centering

    \begin{subfigure}[t]{0.48\textwidth}
        \centering
        \includegraphics[
            width=\linewidth,
          keepaspectratio,
         trim=15 5 10 5,
          clip
        ]{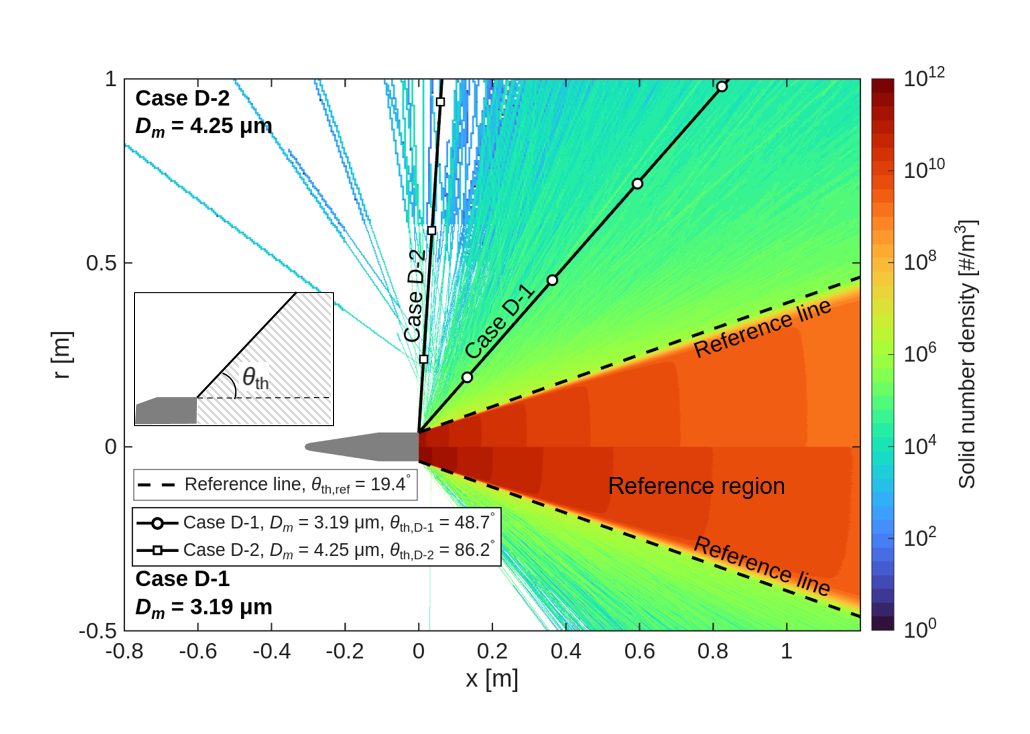}
        \caption{Solid number density contours and dispersion angles}
        \label{fig:sol_nrho_D}
    \end{subfigure}
    \hfill
    \begin{subfigure}[t]{0.48\textwidth}
        \centering
        \includegraphics[
            width=\linewidth,
          keepaspectratio,
         trim=15 5 10 5,
          clip
        ]{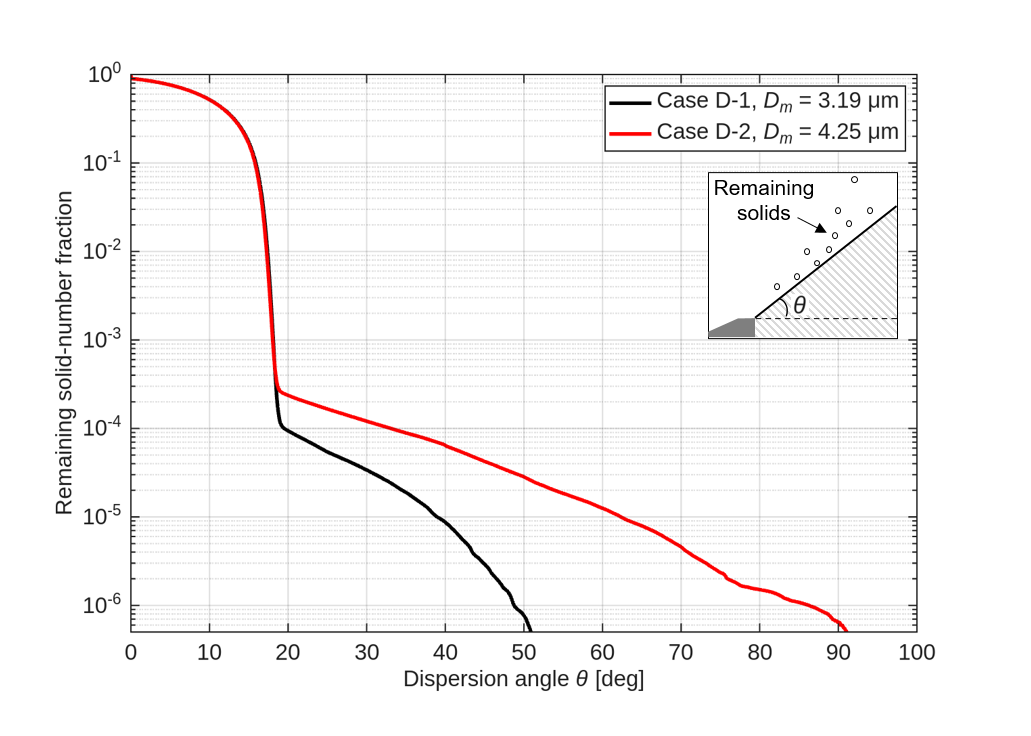}
        \caption{Remaining solid-number fraction versus dispersion angle}
        \label{fig:sol_angle_D}
    \end{subfigure}

    \caption{Alumina particle dispersion for different size distributions.}
    \label{fig:Solid_dispersion_D}
\end{figure}
The alumina particle size distribution can vary with nozzle geometry and combustion-chamber conditions\cite{hermsen1981aluminum}. To examine the effect of size distribution on alumina particle dispersion, the STAR-27 distribution with $D_m=3.19~\mu\mathrm{m}$ is compared with the JAXA M-V third-stage distribution with $D_m=4.25~\mu\mathrm{m}$\cite{bernigaud2026impact}. The alumina particle inflow conditions for the two cases are listed in Table~\ref{tab:D_conditions}. Case D-1 uses the same conditions as case A-3 in Section~\ref{subsec:Effects of gas-solid and solid-solid interactions}, with $D_m=3.19~\mu\mathrm{m}$. For case D-2, the size distribution with $D_m=4.25~\mu\mathrm{m}$ is discretized using Lloyd’s algorithm to determine the representative diameter $D_l$ for each size class. Fig.~\ref{fig:Solid_dispersion_D} compares alumina particle dispersion for the two size distributions. Fig.~\ref{fig:Solid_dispersion_D}(\subref{fig:sol_nrho_D}) shows the solid number density contours for case D-1 in the lower half and case D-2 in the upper half. The black lines labeled D-1 and D-2 mark the dispersion boundaries; the case A-2 reference line is shown for comparison. The dispersion angle in case D-2, $\theta_{\mathrm{th,D-2}}=86.2^\circ$, is larger than that in case D-1, $\theta_{\mathrm{th,D-1}}=48.7^\circ$. Eqs.~(\ref{eq:post_collision_velocity_i}) and (\ref{eq:post_collision_velocity_j}) indicate that a larger difference in $D_l$ between colliding particles increases the mass-ratio term for the smaller particle, whereas a larger difference in $U_s$ increases the pre-collision relative velocity. Together, these effects produce larger collision-induced velocity changes and a larger dispersion angle in case D-2. Fig.~\ref{fig:Solid_dispersion_D}(\subref{fig:sol_angle_D}) shows the remaining solid-number fraction versus dispersion angle for cases D-1 and D-2. In case D-2, the larger differences in $U_s$ among size classes allow more particles to reach large angles, so the dispersion angle begins increasing at a higher remaining solid-number fraction and reaches a larger terminal angle than in case D-1. The terminal dispersion angle in case D-2 exceeds $90^\circ$, indicating that solid–solid collisions transport alumina particles upstream and may increase the risk of their impinging on the rocket surface. Thus, accounting for solid–solid collisions is important for accurately predicting alumina particle trajectories and assessing this risk.

\subsubsection{Number of discrete solid-particle size classes}
\label{subsec:Number of discrete solid particle size classes}
% 5.3.4.1. Descripsion of test case and comparison of solid dispersion of different discretization number
\begin{table}[t]
    \centering
    \caption{Alumina particle inflow conditions at the nozzle exit for case E.}
    \label{tab:E_conditions}

    \small
    \setlength{\tabcolsep}{5pt}

    \resizebox{\textwidth}{!}{%
    \begin{tabular}{
        cccc | cccc | cccc | cccc
    }

    \hline\hline

    \multicolumn{4}{c|}{Case E-1} &
    \multicolumn{4}{c|}{Case E-2} &
    \multicolumn{4}{c|}{Case E-3} &
    \multicolumn{4}{c}{Case E-4} \\

    \hline

    $D_l$ [$\mu$m] & $n_s$ [m$^-3$] & $U_s$ [m/s] & $T_s$ [K] &
    $D_l$ [$\mu$m] & $n_s$ [m$^-3$] & $U_s$ [m/s] & $T_s$ [K] &
    $D_l$ [$\mu$m] & $n_s$ [m$^-3$] & $U_s$ [m/s] & $T_s$ [K] &
    $D_l$ [$\mu$m] & $n_s$ [m$^-3$] & $U_s$ [m/s] & $T_s$ [K] \\

    \hline

    1.02 & $4.365 \times 10^{11}$ & 3109 & 1435 &
    1.17 & $3.716 \times 10^{11}$ & 3109 & 1436 &
    1.41 & $2.912 \times 10^{11}$ & 3107 & 1437 &
    1.86 & $1.907 \times 10^{11}$ & 3102 & 1440 \\

    2.08 & $5.033 \times 10^{10}$ & 3100 & 1442 &
    2.53 & $3.326 \times 10^{10}$ & 3093 & 1446 &
    3.34 & $1.713 \times 10^{10}$ & 3079 & 1456 & 
    5.42 & $4.555 \times 10^{9}$ & 3024 & 1493\\

    3.28 & $1.080 \times 10^{10}$ & 3080 & 1455 &
    4.20 & $5.618 \times 10^{9}$ & 3059 & 1469 &
    6.13 & $1.853 \times 10^{9}$ & 3000 & 1509 &
    13.26 & $1.341 \times 10^{8}$ & 2647 & 1747\\

    4.76 & $2.821 \times 10^{9}$ & 3044 & 1479 &
    6.48 & $1.111 \times 10^{9}$ & 2987 & 1518 &
    10.83 & $1.982 \times 10^{8}$ & 2786 & 1654 &
    - & - & - & - \\

    6.69 & $7.827 \times 10^{8}$ & 2980 & 1522 &
    9.86 & $2.143 \times 10^{8}$ & 2837 & 1619 &
    21.10 & $1.336 \times 10^{7}$ & 2153 & 2080 &
    - & - & - & -\\

    9.33 & $2.125 \times 10^{8}$ & 2863 & 1601 &
    15.53 & $3.432 \times 10^{7}$ & 2508 & 1841 &
    - & - & - & - &
    - & - & - & -\\

    13.23 & $5.222 \times 10^{7}$ & 2649 & 1745 &
    27.74 & $3.359 \times 10^{6}$ & 1759 & 2346 &
    - & - & - & - &
    - & - & - & - \\

    19.73 & $1.039 \times 10^{7}$ & 2240 & 2021 &
    - & - & - & - &
    - & - & - & - &
    - & - & - & - \\

    33.57 & $1.276 \times 10^{6}$ & 1463 & 2545 &
    - & - & - & - &
    - & - & - & - &
    - & - & - & - \\

    \hline\hline

    \end{tabular}
    }
\end{table}

\begin{figure}[t]
    \centering

    \begin{subfigure}[t]{0.48\textwidth}
        \centering
        \includegraphics[
            width=\linewidth,
          keepaspectratio,
         trim=15 5 10 5,
          clip
        ]{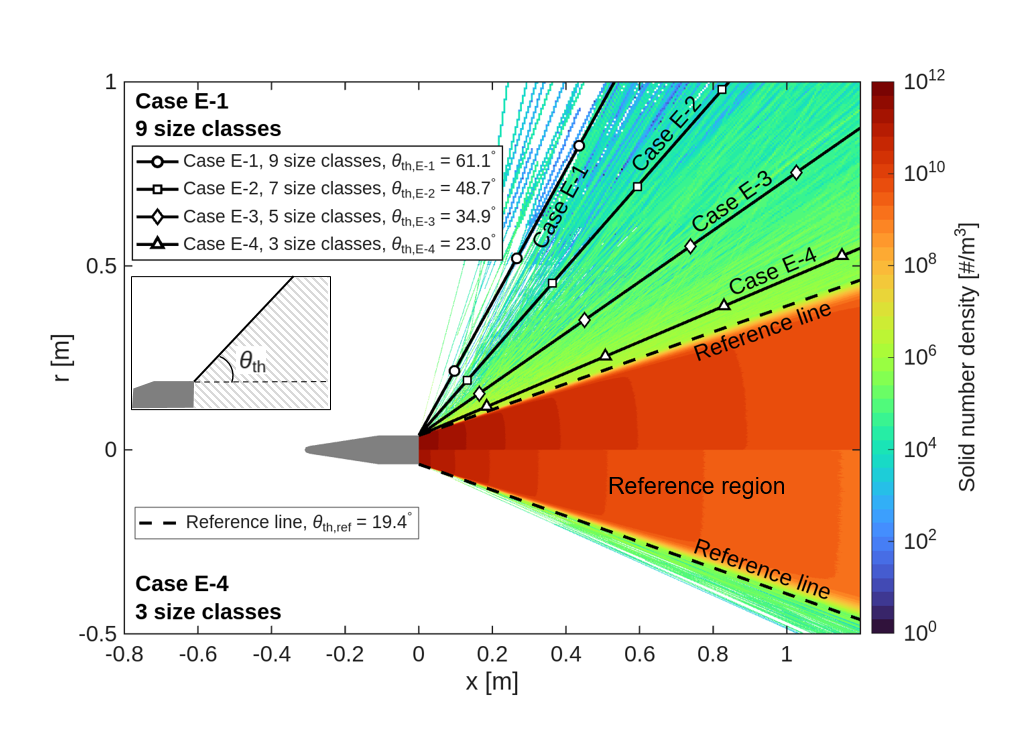}
        \caption{Solid number density contours and dispersion angles}
        \label{fig:sol_nrho_E}
    \end{subfigure}
    \hfill
    \begin{subfigure}[t]{0.48\textwidth}
        \centering
        \includegraphics[
            width=\linewidth,
          keepaspectratio,
         trim=15 5 10 5,
          clip
        ]{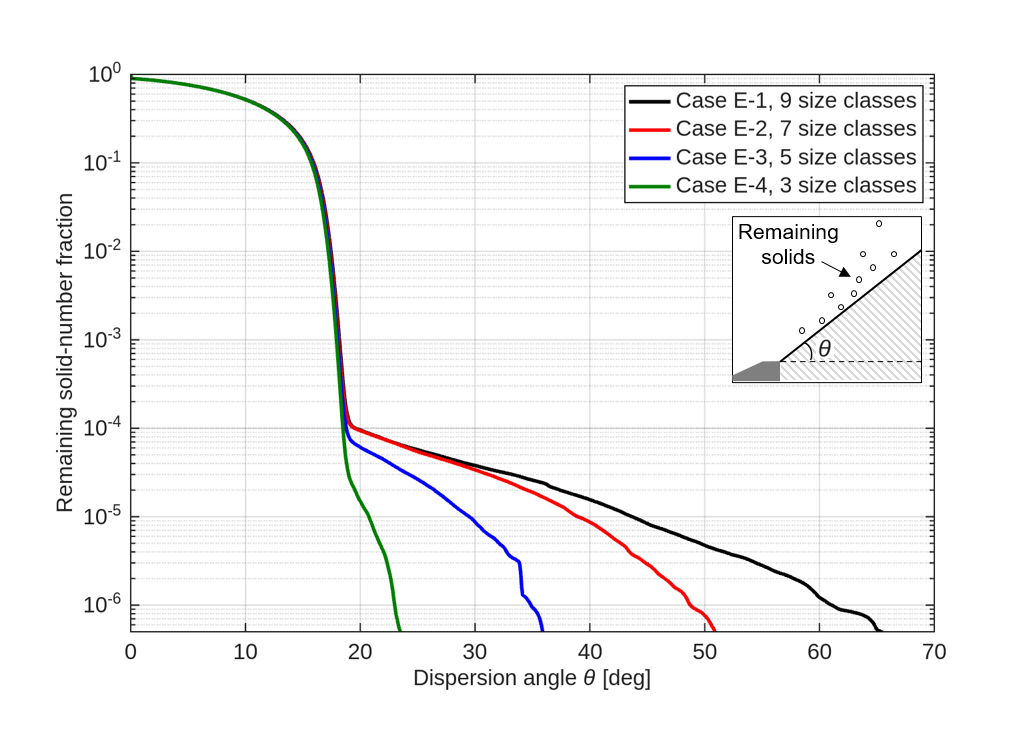}
        \caption{Remaining solid-number fraction versus dispersion angle}
        \label{fig:sol_angle_E}
    \end{subfigure}

    \caption{Alumina particle dispersion for different numbers of size classes.}
    \label{fig:Solid_dispersion_E}
\end{figure}
In most of the simulations described in the preceding sections, the alumina particle size distribution is represented by seven size classes. This section examines how the number of size classes affects alumina particle dispersion. Four cases with different numbers of size classes are considered, as summarized in Table~\ref{tab:E_conditions}. Case E-2 uses seven size classes and has the same conditions as case A-3 in Section~\ref{subsec:Effects of gas-solid and solid-solid interactions}. Cases E-1, E-3, and E-4 use 9, 5, and 3 size classes, respectively. Fig.~\ref{fig:Solid_dispersion_E} compares alumina particle dispersion for different numbers of size classes. Fig.~\ref{fig:Solid_dispersion_E}(\subref{fig:sol_nrho_E}) shows contours of solid number density for cases E-1 and E-4 in the upper and lower halves, respectively. Black lines labeled E-1 through E-4 mark the dispersion boundaries; the case A-2 reference line is shown for comparison. The dispersion angle increases with the number of size classes: $\theta_{\mathrm{th,E-1}}=61.1^\circ$, $\theta_{\mathrm{th,E-2}}=48.7^\circ$, $\theta_{\mathrm{th,E-3}}=34.9^\circ$, and $\theta_{\mathrm{th,E-4}}=23.0^\circ$. As the number of size classes increases, the $D_l$ values span a broader range and the variation in $U_s$ among classes increases. Together, these effects can produce larger collision-induced velocity changes and dispersion angles. Fig.~\ref{fig:Solid_dispersion_E}(\subref{fig:sol_angle_E}) shows the remaining solid-number fraction versus dispersion angle for cases E-1 through E-4. As the number of size classes increases, the profiles extend to larger terminal dispersion angles, reflecting the greater variation in $U_s$ among the classes. This substantial variation in predicted dispersion among the tested cases highlights the importance of accurately representing the continuous alumina particle size distribution.

\section{Conclusion}
\label{sec:Conclusion}
% 6.1.1.1. - Summary and future work
This study investigated the effects of solid–solid collisions on alumina particle dispersion in high-altitude SRM exhaust plumes. The Burt–GSS hybrid model for gas–solid interactions and the HS model for solid–solid interactions were implemented within the DSMC framework. The HS model implementation was verified through momentum and total energy conservation tests. In the high-altitude SRM exhaust plume, gas–solid interactions with alumina particles that were slower and hotter than the gas limited the acceleration and cooling of the combustion gas as it expanded into the rarefied atmosphere. For the nozzle-exit conditions prescribed in this study, the inclusion of solid–solid collisions had little effect on the velocity and temperature of the combustion gas. Nevertheless, the inclusion of solid–solid collisions increased the dispersion angle from $19.4^\circ$ to $48.7^\circ$ under identical solid-particle inflow conditions. The alumina particle dispersion also depended on the coefficient of restitution and the particle size distribution. Dispersion increased with the coefficient of restitution, highlighting the need to estimate it accurately for reliable predictions. The dispersion was affected by particle size and the axial velocity assigned to each size class at the nozzle exit. Differences in these velocities promoted solid–solid collisions, while particle-size differences amplified the resulting collision-induced velocity changes, thereby increasing dispersion. The size distribution with the larger mass-median diameter produced greater alumina particle dispersion, with the dispersion angle reaching $86.2^\circ$. At this dispersion level, solid–solid collisions also transported some alumina particles upstream, potentially increasing the risk of impingement on the rocket surface. The predicted alumina particle dispersion increased with the number of discrete size classes, highlighting the need to represent the continuous alumina particle size distribution accurately. Taken together, these results show that solid–solid collisions should be considered for accurate predictions of alumina particle dispersion and upstream transport in high-altitude SRM exhaust plumes. A limitation of this study is that the nozzle-exit flow conditions were prescribed using simplified assumptions. Future work will simulate the gas–solid multiphase flow inside the nozzle to obtain more realistic nozzle-exit conditions. These simulations will also account for the possibility that some alumina particles remain liquid near the exit because of the high temperatures\cite{song2024investigation}. Methods based on the Fokker–Planck or Bhatnagar–Gross–Krook models will be considered for the gas phase to improve computational efficiency in the nozzle’s high-density regions\cite{jun2018FP, kim2025FPmo, kim2025FPdi, kim2025FP2nd, kim2026particle}.

\begin{acknowledgments}
This work was supported by the Institute of Civil Military Technology Cooperation funded by the Defense Acquisition Program Administration and Ministry of Trade, Industry and Energy of Korean government under grant (No. 22-CM-EC-22).
\end{acknowledgments}

\section*{Data Availability}
The data that support the findings of this study are available from the corresponding author upon reasonable request.

\bibliography{References}

\end{document}